\documentclass[11pt]{article}
\usepackage[margin=0.92in]{geometry}
\usepackage[T1]{fontenc}
\usepackage[utf8]{inputenc}
\usepackage{amsmath,amssymb,bm,booktabs,graphicx,float,xcolor}
\usepackage{fix-cm}
\usepackage{newtxtext,newtxmath}
\usepackage[numbers,sort&compress]{natbib}
\usepackage[colorlinks=true,linkcolor=blue!65!black,citecolor=blue!65!black,urlcolor=blue!65!black]{hyperref}


\usepackage[font=small,labelfont=bf]{caption}
\usepackage[section]{placeins}
\newcommand{\iu}{\mathrm{i}}
\newcommand{\eu}{\mathrm{e}}
\newcommand{\dd}{\mathrm{d}}
\newcommand{\tr}{\operatorname{Tr}}
\newcommand{\vk}{\mathbf{k}}
\newcommand{\vQ}{\mathbf{Q}}
\newcommand{\vq}{\mathbf{q}}
\newcommand{\vT}{\mathbf{T}}
\newcommand{\vr}{\mathbf{r}}
\newcommand{\vR}{\mathbf{R}}
\newcommand{\vd}{\mathbf{d}}
\newcommand{\mA}{\mathbf{A}}
\newcommand{\mC}{\mathbf{C}}
\newcommand{\mD}{\mathbf{D}}
\newcommand{\mF}{\mathbf{F}}
\newcommand{\mG}{\boldsymbol{\Gamma}}

\newcommand{\mM}{\mathbf{M}}
\newcommand{\mP}{\mathbf{P}}
\newcommand{\mS}{\mathbf{S}}
\newcommand{\mU}{\mathbf{U}}
\newcommand{\mV}{\mathbf{V}}
\newcommand{\mX}{\mathbf{X}}
\newcommand{\mY}{\mathbf{Y}}
\newcommand{\mg}{\mathbf{g}}
\newcommand{\muv}{\mathbf{u}}
\newcommand{\mb}{\mathbf{b}}
\newcommand{\mr}{\mathbf{r}}
\newcommand{\mz}{\mathbf{z}}
\newcommand{\ket}[1]{\lvert #1\rangle}
\newcommand{\bra}[1]{\langle #1\rvert}
\newcommand{\braket}[2]{\langle #1\vert #2\rangle}
\newcommand{\ETF}{\mathrm{ETF}}
\newcommand{\AO}{\mathrm{AO}}
\newcommand{\MO}{\mathrm{MO}}

\newcommand{\Hxc}{\mathrm{Hxc}}
\newcommand{\xc}{\mathrm{xc}}
\newcommand{\cell}{\mathrm{cell}}
\newcommand{\hBN}{\textit{h}-BN}

\newcommand{\PaperTitle}{Analytic Multi-\(\vk\) Nonadiabatic Coupling Vectors in Periodic TDDFT with Numerical Atomic Orbitals}
\title{\textbf{\PaperTitle}}

\author{Shane Xu$^\dagger$\\[4pt]
\small\textit{College of Chemistry and Molecular Engineering, Peking University}\\[2pt]
\small$^\dagger$\texttt{shanexu@stu.pku.edu.cn}}
\date{}

\begin{document}
\maketitle

\begin{abstract}
We derive and implement analytic multi-\(\vk\) nonadiabatic coupling vectors (NACVs) between excited states in periodic time-dependent density functional theory using numerical atomic orbitals and the Tamm--Dancoff approximation.
For excitations and lattice distortions of zero crystal momentum, we verify the Cartesian derivatives by finite differences of many-electron overlaps and by comparison with a commensurate supercell.
In a periodic LiH chain, the energy gap stabilizes before the NACV, and a small change in the direction of the vector delays convergence of a weak transverse coupling.
In monolayer hexagonal boron nitride, the NACV changes little as the mesh is refined, yet the tangential interstate nonadiabatic force changes substantially because the splitting of the two states remains sensitive to the mesh.

\end{abstract}

\section{Introduction}

Excited-state energies, excited-state forces, and interstate nonadiabatic forces together describe the first-order response of electronic states to a lattice distortion.
In a fixed basis of adiabatic states at a reference geometry, the energies specify the diagonal elements of the electronic Hamiltonian and the forces give their negative gradients.
For two distinct, nondegenerate eigenstates, a small displacement \(\delta\vR\) induces an off-diagonal matrix element \(\mathbf h_{IJ}\cdot\delta\vR\) to first order, with the sign convention\cite{Faraji2018}
\begin{equation}
 \mathbf h_{IJ}=(E_J-E_I)\vd_{IJ},\qquad
 \vd_{IJ}=\braket{\Psi_I}{\nabla_{\vR}\Psi_J}.
 \label{eq:force-gap}
\end{equation}
The nonadiabatic coupling vector (NACV) \(\vd_{IJ}\) describes the change in the electronic states themselves.
For locally smooth phases, \(\braket{\Psi_I(\vR)}{\Psi_J(\vR+\delta\vR)}=\vd_{IJ}\cdot\delta\vR+\mathcal O(\|\delta\vR\|^2)\).
Along a trajectory, its projection onto the nuclear velocity enters the evolution of electronic amplitudes.\cite{Tully1990,CoferShabica2022}
At a fixed geometry, contracting \(\mathbf h_{IJ}\) with the zero-point displacement of a phonon gives an off-diagonal exciton--phonon matrix element in the adiabatic representation.\cite{Liu2023}

Linear-response time-dependent density functional theory (LR-TDDFT) yields excitation energies and transition amplitudes without supplying explicit many-electron eigenfunctions.
The evaluation of derivative couplings therefore requires a prescription for the excited states or their response to nuclear motion.\cite{Chernyak2000,Baer2002}
For couplings between two excited states, molecular formulations include quadratic response theory and direct differentiation of auxiliary wavefunctions.\cite{Li2014a,Li2014b,Zhang2015,Ou2015}
Within the Tamm--Dancoff approximation (TDA),\cite{Hirata1999} Ou and co-workers differentiated both the excitation amplitudes and the singly excited Kohn--Sham (KS) determinants.\cite{Ou2014}
With atom-centered orbitals the latter derivative includes the motion of the basis functions with the nuclei.\cite{Fatehi2011,Ou2014}
Recent molecular implementations have tested analytic couplings near conical intersections and examined how approximations to the electronic response affect nearly degenerate states.\cite{Jing2026,Pu2026}

In a crystal, the displacement pattern determines which electronic states can couple.
For a zone-center optical phonon, translationally equivalent atoms in different primitive cells move in phase, while different atoms within a cell can move in opposite directions.
This is the long-wavelength limit relevant to first-order Raman scattering.\cite{Reichardt2020Raman}
Displacing only one replica of an atom in a supercell introduces a superposition of commensurate perturbation wavevectors \(\vq\).\cite{Box2023Friction}
A perturbation of wavevector \(\vq\) connects excitations of total crystal momenta \(\vQ\) and \(\vQ+\vq\).\cite{Chen2020,Liu2023}
Even for \(\vQ=\vq=\mathbf0\), the electron and hole in a vertical transition can share any Bloch wavevector \(\vk\) in the Brillouin zone (BZ).
The electronic mesh determines which of these transitions enter the excitation and how they contribute to its nuclear response.

Zhang and Lu formulated first-order nonadiabatic couplings for extended systems using plane waves and the projector augmented-wave method.\cite{Zhang2018}
Liu, Lu, and Zhang developed a plane-wave TDDFT formulation for excitons at finite crystal momenta and computed exciton--phonon matrix elements in monolayer semiconductors.\cite{Liu2023}
Recent supercell calculations have addressed internal conversion in spin defects and extended the treatment of nonadiabatic couplings to the Bethe--Salpeter equation.\cite{Villani2026,VillaniNAC2026}
In a crystal described by numerical atomic orbitals (NAOs), moving an atom changes the nonorthogonal Bloch basis at every \(\vk\) point.
The orbital response to a nuclear displacement couples different \(\vk\) points through the induced density and, for hybrid functionals, through exact exchange.

Here we derive analytic multi-\(\vk\) NACVs between periodic TDA excited states in a nonorthogonal NAO basis and implement them for semilocal and hybrid functionals.
For \(\vQ=\vq=\mathbf0\), we combine the moving-basis terms with an adjoint formulation of the complex orbital response to obtain all Cartesian components for a pair of states.
We verify the derivatives by finite differences and compare them with the sum of the corresponding derivatives in a commensurate \(\Gamma\)-point supercell.

An accurate excitation energy on a finite mesh gives little information about the direction of the NACV.
Conversely, even a stable NACV can yield a poorly converged force if the splitting of the two states is sensitive to the mesh.
\emph{Within a fixed TDDFT approximation, how can we tell whether the electronic \(\vk\) mesh resolves the coupling along a chosen lattice distortion?}
We first examine which states participate in a crossing in strained cubic BN.
For a periodic LiH chain and monolayer hexagonal boron nitride (\hBN{}), we then separate the effects of the energy gap, NACV magnitude, and NACV direction on the projected interstate force.

\section{Theory}
\label{sec:theory}

\subsection{Direct differentiation of periodic excited states}
\label{sec:moving-ao}

We consider spin-conserving excitations of an insulating KS reference with integer occupations.
At \(\vQ=\mathbf0\), each determinant \(\ket{\Phi_{ai\vk\sigma}}\) promotes an electron of spin \(\sigma\) from occupied band \(i\) to virtual band \(a\) at the same \(\vk\).
We use an unreduced uniform mesh \(\mathcal K\) of \(N_k\) points with weights \(w_\vk=1/N_k\) and write the TDA auxiliary state as\cite{Ou2014}
\begin{equation}
 \ket{\Psi_I(\vR)}
 = \sum_{\vk\in\mathcal K}\sum_{\sigma ai} X^I_{ai\vk\sigma}(\vR)
   \ket{\Phi_{ai\vk\sigma}(\vR)}.
 \label{eq:aux-wf}
\end{equation}
We collect the complex amplitudes in a vector \(\mX^I\) whose blocks \(\mX^I_{\vk\sigma}\) have virtual rows and occupied columns. The excitation energies \(\omega_I\) and amplitudes satisfy
\begin{equation}
 \mA\,\mX^I = \omega_I\,\mX^I,
 \qquad
 \mX^{I,\dagger}\mX^J
 = \sum_{\vk\in\mathcal{K}}\sum_{\sigma}
   \tr\!\bigl[\mX^{I,\dagger}_{\vk\sigma}\mX^J_{\vk\sigma}\bigr]
 = \delta_{IJ}.
 \label{eq:tda-eigen}
\end{equation}
The interaction kernel in \(\mA\) couples transitions at different \(\vk\) points even though each promotion conserves crystal momentum.
With crystal-normalized determinants the kernel carries the mesh weights, so the scalar product in eq~\ref{eq:tda-eigen} needs no additional weights (Supporting Information, SI, Section~\ref{sec:si-weights}).

Let \(\xi=R_{\kappa\alpha}\) displace atom \(\kappa\) along Cartesian direction \(\alpha\) in every primitive cell. This perturbation has wavevector \(\vq=\mathbf 0\) and preserves \(\vQ\). We hold the lattice vectors and fractional wavevectors fixed and write \(B^\xi=\partial_\xi B\). Differentiating eq~\ref{eq:aux-wf} gives separate contributions from the amplitudes and the determinants,\cite{Ou2014}
\begin{equation}
 d^\xi_{IJ}
 \equiv \braket{\Psi_I}{\Psi^\xi_J}
 = \mX^{I,\dagger}\mX^{J,\xi} + \mX^{I,\dagger}\mG^\xi\mX^J,
 \qquad
 \mG^\xi_{ai\vk\sigma,bj\vk'\tau}
 = \braket{\Phi_{ai\vk\sigma}}{\Phi^\xi_{bj\vk'\tau}}.
 \label{eq:nac-split}
\end{equation}
For \(I\ne J\) with \(\Delta\omega_{IJ}=\omega_J-\omega_I\ne0\), we project the derivative of the TDA eigenproblem onto \(\mX^{I,\dagger}\). Orthogonality removes the term proportional to \(\omega_J^\xi\), giving
\begin{equation}
 d^\xi_{IJ}
 = \frac{\mX^{I,\dagger}\mA^\xi\mX^J}{\Delta\omega_{IJ}}
   + \mX^{I,\dagger}\mG^\xi\mX^J.
 \label{eq:covariant-num}
\end{equation}
Multiplying eq~\ref{eq:covariant-num} by \(\Delta\omega_{IJ}\) defines the interstate nonadiabatic force for these auxiliary states,
\begin{equation}
 h^\xi_{IJ}=\Delta\omega_{IJ}d^\xi_{IJ}
 =\mX^{I,\dagger}\mA^\xi\mX^J+
 \Delta\omega_{IJ}\mX^{I,\dagger}\mG^\xi\mX^J .
 \label{eq:full-h}
\end{equation}
The gap fixes neither the matrix derivative nor the rotation of the determinants.
We first evaluate the determinant term in a basis that moves with the nuclei.

\subsection{Orbital response in a moving NAO basis}
\label{sec:orbital-response}

Within the full TDA singles space, separate unitary rotations of the occupied and virtual orbitals leave the interstate coupling unchanged when the determinants and amplitudes are transformed together.\cite{Ou2014} We choose canonical orbitals at the reference geometry and determine only rotations between the occupied and virtual spaces upon displacement.

We expand the crystal-normalized orbitals as \(\psi_{p\vk\sigma}=\sum_\mu\chi_{\mu\vk} C_{\mu p,\vk\sigma}\), where \(\chi_{\mu\vk}\) is the Bloch sum of the translated NAOs \(\chi_{\mu\vT}\). Our phase convention is
\[
 \chi_{\mu\vk}=N_k^{-1/2}\sum_{\vT}\eu^{2\pi\iu\vk\cdot\vT}\chi_{\mu\vT}.
\]
The NAOs move with the nuclei. Differentiating the overlap \((\mS_\vk)_{\mu\nu}=\braket{\chi_{\mu\vk}}{\chi_{\nu\vk}}\) therefore gives a ket derivative and a bra derivative,
\begin{equation}
 (\mS^{\mathrm{R},\xi}_\vk)_{\mu\nu}
 = \braket{\chi_{\mu\vk}}{\chi^\xi_{\nu\vk}}
 = \sum_{\vT}\eu^{2\pi\iu\vk\cdot\vT}\braket{\chi_{\mu\mathbf{0}}}{\chi^\xi_{\nu\vT}},
 \qquad
 \mS^{\mathrm{L},\xi}_\vk = (\mS^{\mathrm{R},\xi}_\vk)^\dagger,
 \label{eq:sr-bloch}
\end{equation}
with \(\mS_\vk^\xi=\mS_\vk^{\mathrm R,\xi}+\mS_\vk^{\mathrm L,\xi}\). Below we suppress \((\vk,\sigma)\) when all matrices belong to the same block. A tilde denotes transformation to the molecular orbital (MO) basis, e.g., \(\widetilde{\mS}^{\mathrm R,\xi}=\mC^\dagger\mS^{\mathrm R,\xi}\mC\).

We expand the coefficient derivative in the complete set of reference MO coefficient vectors,\cite{Shang2017}
\[
 \mC^\xi=\mC\mV^\xi .
\]
The derivative of \(\psi_q\) contains changes in both the coefficients and the basis functions,
\[
 \ket{\psi_q^\xi}=\sum_p\ket{\psi_p} V^\xi_{pq}
                  +\sum_\mu\ket{\chi_\mu^\xi} C_{\mu q}.
\]
Projecting onto \(\bra{\psi_p}\) and using the orthonormality of the reference orbitals gives the orbital connection
\[
 g^\xi_{pq}=\braket{\psi_p}{\psi_q^\xi}
 =\sum_r\delta_{pr}V^\xi_{rq}
 +\sum_{\nu\mu} C^*_{\nu p}\braket{\chi_\nu}{\chi^\xi_\mu}C_{\mu q}
 = V^\xi_{pq}+\widetilde S^{\mathrm R,\xi}_{pq}.
\]
Differentiating \(\mC^\dagger\mS\mC=\mathbf 1\) relates the two off-diagonal blocks,
\[
 \mV^\xi+(\mV^\xi)^\dagger=-\widetilde{\mS}^\xi,\qquad
 \mV^\xi_{\mathrm{ov}}=-(\mV^\xi_{\mathrm{vo}})^\dagger-\widetilde{\mS}^\xi_{\mathrm{ov}} .
\]

The perturbative electron translation factor (ETF) prescription subtracts the contribution of the antisymmetrized atomic orbital (AO) overlap derivative from the interstate coupling.\cite{Fatehi2011,Athavale2023} For complex Bloch orbitals, the corresponding matrix in the MO basis is
\[
 \widetilde{\mS}^{\mathrm A,\xi}
 =\tfrac12\bigl(\widetilde{\mS}^{\mathrm R,\xi}-\widetilde{\mS}^{\mathrm L,\xi}\bigr).
\]
To isolate this contribution in the orbital connection, we define
\begin{equation}
 \mU^\xi\equiv\mg^\xi-\widetilde{\mS}^{\mathrm A,\xi}
   =\mV^\xi+\tfrac12\widetilde{\mS}^\xi,\qquad
 \mC^\xi=\mC\bigl(\mU^\xi-\tfrac12\widetilde{\mS}^\xi\bigr).
 \label{eq:orb-conn}
\end{equation}
The orthonormality condition implies \((\mU^\xi)^\dagger=-\mU^\xi\). We choose zero rotations within each subspace relative to the symmetrically reorthonormalized reference orbitals. In occupied--virtual order,
\[
 \mU^\xi=\begin{pmatrix}
 \mathbf 0&-(\muv^\xi)^\dagger\\
 \muv^\xi&\mathbf 0
 \end{pmatrix}.
\]
Only \(\muv^\xi\) must be determined from the coupled-perturbed Kohn--Sham (CPKS) equations.

For two distinct TDA excited states, the determinant term in eq~\ref{eq:covariant-num} samples only the occupied--occupied and virtual--virtual blocks of \(\mg^\xi\) (SI, Section~\ref{sec:si-weights}). In this orbital frame those blocks come entirely from \(\widetilde{\mS}^{\mathrm A,\xi}\). The response \(\muv^\xi\) enters through \(\mA^\xi\). Restoring the wavevector and spin labels gives the full interstate coupling,
\begin{equation}
 d^\xi_{IJ}
 =\underbrace{\frac{\mX^{I,\dagger}\mA^\xi\mX^J}
                   {\Delta\omega_{IJ}}}_{d_{IJ}^{\ETF,\xi}}
 +\sum_{\vk\sigma}\tr\!\left[
 \mD^{IJ}_{\vk\sigma}\widetilde{\mS}^{\mathrm A,\xi}_{\vk\sigma}
 \right],
 \label{eq:etf-split}
\end{equation}
where the unrelaxed interstate density matrix \(\mD^{IJ}\) has nonzero blocks
\[
 \mD^{IJ}_{\mathrm{vv},\vk\sigma}=\mX^J_{\vk\sigma}\mX^{I,\dagger}_{\vk\sigma},
 \qquad
 \mD^{IJ}_{\mathrm{oo},\vk\sigma}=-\mX^{I,\dagger}_{\vk\sigma}\mX^J_{\vk\sigma}.
\]
For a ground-to-excited transition, the determinant term probes the occupied--virtual block,
\begin{equation}
 d^\xi_{0J}=\braket{\Phi_0}{\Psi_J^\xi}
 =\underbrace{-\sum_{\vk\sigma ai}X^J_{ai\vk\sigma}(u^\xi_{ai\vk\sigma})^*}_{d^{\ETF,\xi}_{0J}}
 +\sum_{\vk\sigma ai} X^J_{ai\vk\sigma}\widetilde S^{\mathrm A,\xi}_{ia,\vk\sigma}.
 \label{eq:s0-nac}
\end{equation}
Here the amplitudes are spin resolved. For a closed-shell reference the spin sum gives a factor of \(\sqrt{2}\) for a normalized spatial singlet amplitude and vanishes for a triplet.

For a rigid translation of all nuclei the TDA matrix is unchanged in a co-moving frame in the limit of exact integration. In that limit the ETF-corrected vector satisfies \(\sum_\kappa d^{\ETF}_{IJ,\kappa\alpha}=0\).

\subsection{Coupled orbital response across the Brillouin zone}
\label{sec:cpks}

For the ETF-corrected part we use the same energy difference, \(h^{\ETF,\xi}_{IJ}=\Delta\omega_{IJ}d^{\ETF,\xi}_{IJ}\).
Equation~\ref{eq:etf-split} gives \(h^{\ETF,\xi}_{IJ}=\mX^{I,\dagger}\mA^\xi\mX^J\). We recover this off-diagonal matrix element from the real quadratic form \(q^\xi(\mY)=\mY^\dagger\mA^\xi\mY\), holding the trial amplitudes \(\mY\) fixed during differentiation. For a real displacement, \(\mA^\xi\) is Hermitian. With \(\mY_\pm=(\mX^I\pm\mX^J)/\sqrt{2}\) and \(\mY_{\pm\iu}=(\mX^I\pm\iu\mX^J)/\sqrt{2}\), the polarization identity gives
\begin{equation}
 h^{\ETF,\xi}_{IJ}
 = \frac{1}{2}\Bigl[q^\xi(\mY_+) - q^\xi(\mY_-)
   - \iu\bigl\{q^\xi(\mY_{+\iu}) - q^\xi(\mY_{-\iu})\bigr\}\Bigr].
 \label{eq:polarization}
\end{equation}

Each trial vector defines a transition density \(\rho_\sigma\) and a difference density matrix \(\mD\) with blocks
\[
 \rho_\sigma(\vr)=\sum_{\vk ai}\sqrt{w_\vk}\,t_{ai\vk\sigma}(\vr)Y_{ai\vk\sigma},
 \quad \mD_{\mathrm{vv},\vk\sigma}=\mY_{\vk\sigma}\mY^\dagger_{\vk\sigma},
 \quad \mD_{\mathrm{oo},\vk\sigma}=-\mY^\dagger_{\vk\sigma}\mY_{\vk\sigma}.
\]
To see why the difference density \(\mD\) enters the derivative, consider the orbital energy difference \(\varepsilon_a-\varepsilon_i\) in SI eq~\ref{eq:casida-blocks}. For a given \(\vk\) and spin, each promotion \(i\to a\) contributes this energy difference with weight \(|Y_{ai}|^2\). Grouping the contributions by orbital gives
\[
\begin{aligned}
 \sum_{ai}|Y_{ai}|^2(\varepsilon_a-\varepsilon_i)
 &=\sum_a\varepsilon_a\underbrace{\sum_i |Y_{ai}|^2}_{D_{aa}}
  -\sum_i\varepsilon_i\underbrace{\sum_a |Y_{ai}|^2}_{-D_{ii}}\\
 &=\tr[\mD\,\mF^{\MO}] .
\end{aligned}
\]
The last equality uses the fact that the KS matrix \(\mF^{\MO}=\mC^\dagger\mF_{\AO}\mC\) is diagonal in the reference canonical orbitals.

Why differentiate the trace instead of the orbital energies alone? The trace is unchanged by rotations within the occupied or virtual space because \(\mD\) and \(\mF^{\MO}\) transform together. We can therefore use the orbitals of eq~\ref{eq:orb-conn} without rediagonalizing the KS matrix after each displacement. For example, two distinct virtual orbitals \(a\) and \(b\) have \(F^{\MO}_{ab}=0\) at the reference geometry, but the slope \((F^{\MO}_{ab})^\xi\) can be nonzero. If both orbitals receive amplitude from the same occupied orbital \(i\), the derivative contains a term \(Y_{ai}^*(F^{\MO}_{ab})^\xi Y_{bi}\) that the orbital energies alone would miss. Holding \(\mY\) fixed also fixes \(\mD\), so the derivative of the trace is \(\tr[\mD(\mF^{\MO})^\xi]\). Including the interaction kernel and summing over the electronic mesh gives
\begin{equation}
\begin{aligned}
 q^\xi(\mY)
 &= \sum_{\vk\sigma}\tr\!\bigl[\mD_{\vk\sigma}(\mF^{\MO}_{\vk\sigma})^\xi\bigr]
    + 2\operatorname{Re}\sum_{\sigma\tau}
      \langle\rho^\xi_\sigma\vert f_{\Hxc}^{\sigma\tau}\vert\rho_\tau\rangle_{\cell}\\
 &\quad + \sum_{\sigma\tau}
      \langle\rho_\sigma\vert (f_{\xc}^{\sigma\tau})^\xi\vert\rho_\tau\rangle_{\cell}
    + q^\xi_{\mathrm{x}}(\mY).
\end{aligned}
 \label{eq:q-derivative}
\end{equation}
The second term describes the change in the transition densities. The third accounts for the change in the semilocal exchange--correlation kernel as the ground-state density responds to the displacement. It involves the third functional derivative of the exchange--correlation energy. The last term is the derivative of the nonlocal exchange contribution to the TDA kernel for hybrid functionals.

The orbital response at each \(\vk\) depends on the density induced by rotations at \emph{all} wavevectors. In particular, the part of the ground-state density response that depends on \(\muv^\xi\) is
\[
 \delta n_\sigma[\muv^\xi](\vr)
 =2\operatorname{Re}\sum_{\vk ai} w_\vk\,t_{ai\vk\sigma}(\vr)u^\xi_{ai\vk\sigma}.
\]
The potential induced by this density acts on every occupied--virtual pair. Differentiating the stationarity condition \((\mF^{\MO}_{\vk\sigma})_{\mathrm{vo}}=\mathbf 0\) gives the coupled equations\cite{Baroni2001,Maschio2013,Shang2017}
\begin{equation}
 (\mathcal{L}\muv^\xi)_{ai\vk\sigma}
 = (\varepsilon_{a\vk\sigma}-\varepsilon_{i\vk\sigma})u^\xi_{ai\vk\sigma}
   + \Bigl[\mV^{\MO}_{\vk\sigma}\bigl[\delta n[\muv^\xi]\bigr]\Bigr]_{ai}
   + \delta F^{\MO,\mathrm{x}}_{ai,\vk\sigma}[\muv^\xi]
 = -b^\xi_{ai\vk\sigma}.
 \label{eq:cpks}
\end{equation}
Here \(\mV^{\MO}[\delta n]\) is the MO matrix of the induced Hartree and exchange--correlation potential. The exchange response \(\delta F^{\MO,\mathrm{x}}\) depends on the changes in the occupied density matrices at all \(\vk'\). The vector \(\mb^\xi\) collects all terms that remain at \(\muv^\xi=\mathbf 0\), including changes in the basis, overlap metric, and integrals. Section~\ref{sec:si-cpks} of the SI derives these terms and gives the explicit expression for \(\mb^\xi\) in eq~\ref{eq:si-cpks-rhs}.

For hybrid functionals we differentiate the localized resolution-of-the-identity representation of exact exchange (RI-EXX)\cite{Lin2020,Lin2021,LinForce2025} using the same interaction as in the ground-state and TDA calculations. Section~\ref{sec:si-ri-exx} of the SI gives the derivatives of the exchange kernel.

\subsection{Adjoint equations for the Cartesian coupling vector}
\label{sec:zvector}

Every Cartesian derivative requires a response \(\muv^\xi\) from eq~\ref{eq:cpks}. The matrix of this linear system is the same for every displacement. Only the right-hand side changes. We show how to use this fact to obtain the entire vector without solving a separate system for each coordinate.

The induced density depends on both \(\muv^\xi\) and its complex conjugate. We can therefore work with the real and imaginary parts as separate real variables. For example, stacking the two parts of any complex vector \(\mathbf v\) gives a real column \(\mathbf v_{\mathbb R}=(\operatorname{Re}\mathbf v,\operatorname{Im}\mathbf v)^{\mathsf T}\), with the ordinary dot product
\[
 \mathbf v_{\mathbb R}^{\mathsf T}\mathbf w_{\mathbb R}
 =\operatorname{Re}(\mathbf v^\dagger\mathbf w)
 \equiv\langle\mathbf v,\mathbf w\rangle_{\mathbb R}.
\]
In this representation the CPKS matrix is real and symmetric on our equal-weight meshes (SI, Section~\ref{sec:si-cpks}).

To see which part of the derivative requires this response, consider \(Q_{\mY}=\mY^\dagger\mA\mY\) at fixed trial amplitudes. Let \(\lambda_j\) denote the real and imaginary parts of the independent orbital rotations relative to the symmetrically reorthonormalized orbitals of eq~\ref{eq:orb-conn}. Their derivatives \(\lambda_j^\xi\) are the entries of \(\muv^\xi_{\mathbb R}\). Since \(Q_{\mY}\) depends on the nuclear coordinate both directly and through these rotations, the chain rule gives
\begin{equation}
\begin{aligned}
 q^\xi(\mY)=\frac{\dd Q_{\mY}}{\dd\xi}
 &=\left.\frac{\partial Q_{\mY}}{\partial\xi}\right|_{\boldsymbol{\lambda}}
   +\sum_j\frac{\partial Q_{\mY}}{\partial\lambda_j}\lambda_j^\xi\\
 &\equiv q^{\xi,0}(\mY)+\langle\mr_{\mY},\muv^\xi\rangle_{\mathbb R}.
\end{aligned}
\label{eq:chain}
\end{equation}
Here \(q^{\xi,0}\) is eq~\ref{eq:q-derivative} evaluated with \(\muv^\xi=\mathbf 0\). It still includes the motion of the basis and the change in the overlap metric. The real and imaginary parts of \(\mr_{\mY}\) store the rotation derivatives \(\partial Q_{\mY}/\partial\lambda_j\) in the same order as \(\muv^\xi_{\mathbb R}\).

\begin{figure}[!htbp]
\centering
\includegraphics[width=\linewidth]{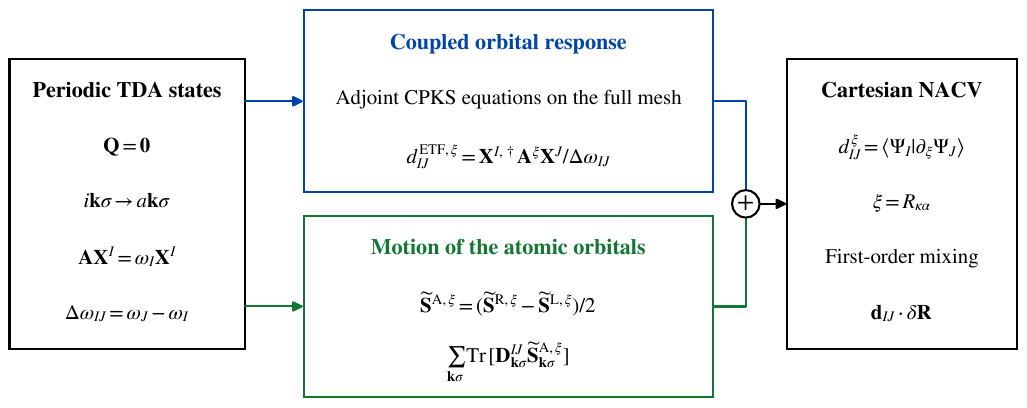}
\caption{Calculation of the analytic multi-\(\vk\) NACV between two periodic TDA excited states. The upper branch evaluates the ETF-corrected nonadiabatic force using the adjoint orbital response and divides it by the excitation energy gap. The lower branch contracts the interstate density matrix with the antisymmetrized overlap derivative of the moving NAOs. Adding the two contributions gives the full Cartesian NACV.}
\label{fig:workflow}
\end{figure}

For a fixed \(\mY\), \(\mr_{\mY}\) is independent of the displacement index \(\xi\). We solve \(\mathcal L\mz_{\mY}=\mr_{\mY}\) once and use the symmetry of the real matrix to move \(\mathcal L\) from one side of the dot product to the other,\cite{Handy1984}
\[
 \langle\mr_{\mY},\muv^\xi\rangle_{\mathbb R}
 =\langle\mathcal L\mz_{\mY},\muv^\xi\rangle_{\mathbb R}
 =\langle\mz_{\mY},\mathcal L\muv^\xi\rangle_{\mathbb R}
 =-\langle\mz_{\mY},\mb^\xi\rangle_{\mathbb R}.
\]
Only differences of quadratic forms enter eq~\ref{eq:polarization}. We can therefore form the corresponding differences of the orbital gradients before solving the adjoint equations,
\begin{equation}
 \mathcal{L}\,\Delta\mz_{\mathrm{Re}} = \mr_{\mY_+} - \mr_{\mY_-},
 \qquad
 \mathcal{L}\,\Delta\mz_{\mathrm{Im}} = \mr_{\mY_{+\iu}} - \mr_{\mY_{-\iu}},
 \label{eq:zvec-diff}
\end{equation}
and obtain each Cartesian component from the same pair of adjoint vectors,
\begin{equation}
\begin{aligned}
 h^{\ETF,\xi}_{IJ}
 &=\tfrac12\Bigl[
   q^{\xi,0}(\mY_+)-q^{\xi,0}(\mY_-)
   -\langle\Delta\mz_{\mathrm{Re}},\mb^\xi\rangle_{\mathbb R}\Bigr]\\
 &\quad-\tfrac{\iu}{2}\Bigl[
   q^{\xi,0}(\mY_{+\iu})-q^{\xi,0}(\mY_{-\iu})
   -\langle\Delta\mz_{\mathrm{Im}},\mb^\xi\rangle_{\mathbb R}\Bigr].
\end{aligned}
 \label{eq:zvector}
\end{equation}
For a real \(\Gamma\)-point calculation with real orbital rotations and TDA amplitudes, the conjugate pair \(\mY_{+\iu},\mY_{-\iu}\) gives identical quadratic forms and orbital gradients. Only the real adjoint equation remains. Figure~\ref{fig:workflow} summarizes the calculation for a pair of excited states. For each Cartesian coordinate, the two branches evaluate the two terms in eq~\ref{eq:etf-split}. The ground-to-excited case is treated in Section~\ref{sec:si-cpks} of the SI.

\section{Results and Discussion}
\label{sec:results}

We implemented the analytic derivatives in the NAO-based linear-response module of ABACUS.\cite{Li2016,Zhou2025} Unless indicated otherwise, the results below refer to the full NACV in eq~\ref{eq:etf-split}. All calculations use spin-conserving excitations without spin--orbit coupling. The SI gives the computational settings for each system.

\subsection{Numerical verification of analytic NACVs}
\label{sec:res-fd}

We first compared the analytic vectors with finite differences (FDs) of many-electron overlaps. At each displaced geometry we solved the ground-state and TDA equations and aligned the phases of the states with those at the reference geometry. Keeping state \(I\) at the reference geometry, we evaluated the derivative of state \(J\) along each Cartesian coordinate \(\xi\) by a fourth-order centered difference,
\begin{equation}
\begin{aligned}
 d^\xi_{IJ,\mathrm{FD}}(s)=\frac{1}{12s}\Big[&
 8\braket{\Psi_I(\xi)}{\Psi_J(\xi+s)}
 -8\braket{\Psi_I(\xi)}{\Psi_J(\xi-s)}\\
 &-\braket{\Psi_I(\xi)}{\Psi_J(\xi+2s)}
 +\braket{\Psi_I(\xi)}{\Psi_J(\xi-2s)}\Big].
\end{aligned}
 \label{eq:fd-ref}
\end{equation}
This procedure tests both terms in eq~\ref{eq:etf-split} without using analytic integral or orbital derivatives.

\begin{table}[tbp]
\centering
\caption{Analytic NACVs and deviations from determinant finite differences. We give the analytic norm \(D=\|\vd\|_2\) and maximum component error \(\delta_{\max}=\max_\xi|d^\xi-d^\xi_{\mathrm{FD}}|\) in \(a_0^{-1}\). The relative vector error is \(\epsilon_d=100\|\vd-\vd_{\mathrm{FD}}\|_2/\|\vd_{\mathrm{FD}}\|_2\) in percent. The second mesh is \(2\times1\times1\) for the molecules and \(2\times2\times2\) for the crystals. State indices and gaps appear in Table~\ref{tab:si-four-xc-errors}.}
\label{tab:dft-fd}
\small
\setlength{\tabcolsep}{5pt}
\begin{tabular}{@{}llcccccc@{}}
\toprule
 & & \multicolumn{3}{c}{\(\Gamma\) only} & \multicolumn{3}{c}{Multiple \(\vk\) points}\\
\cmidrule(lr){3-5}\cmidrule(l){6-8}
System & Functional & \(D\) & \(\delta_{\max}\) & \(\epsilon_d\) & \(D\) & \(\delta_{\max}\) & \(\epsilon_d\)\\
\midrule
LiH & LDA & 0.0437 & \(9.37\times 10^{-7}\) & 0.0028 & 0.0437 & \(9.37\times 10^{-7}\) & 0.0028 \\
 & PBE & 0.1428 & \(3.30\times 10^{-5}\) & 0.0247 & 0.1428 & \(3.30\times 10^{-5}\) & 0.0247 \\
 & B3LYP & 0.0468 & \(1.65\times 10^{-5}\) & 0.0493 & 0.0468 & \(1.65\times 10^{-5}\) & 0.0493 \\
\addlinespace[3pt]
NH & LDA & 0.0699 & \(3.72\times 10^{-5}\) & 0.0598 & 0.0699 & \(3.72\times 10^{-5}\) & 0.0598 \\
 & PBE & 3.6372 & \(5.65\times 10^{-5}\) & 0.0022 & 3.6372 & \(5.65\times 10^{-5}\) & 0.0022 \\
 & B3LYP & 0.1078 & \(4.82\times 10^{-5}\) & 0.0594 & 0.1078 & \(4.82\times 10^{-5}\) & 0.0594 \\
\addlinespace[3pt]
MgO & LDA & 0.8759 & \(9.38\times 10^{-4}\) & 0.1236 & 0.6365 & \(1.32\times 10^{-3}\) & 0.3929 \\
 & PBE & 0.8417 & \(1.90\times 10^{-5}\) & 0.0024 & 0.6037 & \(1.29\times 10^{-3}\) & 0.4037 \\
 & B3LYP & 0.9493 & \(8.58\times 10^{-6}\) & 0.0012 & 0.8331 & \(1.64\times 10^{-3}\) & 0.3212 \\
\addlinespace[3pt]
MnO & LDA & 0.8060 & \(7.39\times 10^{-5}\) & 0.0192 & 0.3944 & \(4.48\times 10^{-5}\) & 0.0186 \\
 & PBE & 3.5033 & \(5.02\times 10^{-4}\) & 0.0190 & 0.7334 & \(9.51\times 10^{-5}\) & 0.0167 \\
 & B3LYP & 5.4271 & \(2.00\times 10^{-4}\) & 0.0046 & 2.4726 & \(3.88\times 10^{-4}\) & 0.0204 \\
\bottomrule

\end{tabular}
\end{table}

Table~\ref{tab:dft-fd} covers two molecules in periodic boxes (closed-shell LiH and triplet NH), distorted rock-salt MgO, and antiferromagnetic MnO. We used the local density approximation (LDA),\cite{Perdew1981} PBE,\cite{Perdew1996} and B3LYP\cite{Becke1993,Stephens1994} at two sampling densities for each system. All 180 Cartesian components across the 24 tests satisfy the criterion in eq~\ref{eq:fd-tol}. Agreement with FD on each mesh tests the derivative for that choice of electronic states. A separate test checks how contributions from different wavevectors combine.

\begin{figure}[!t]
\centering
\includegraphics[width=.96\linewidth]{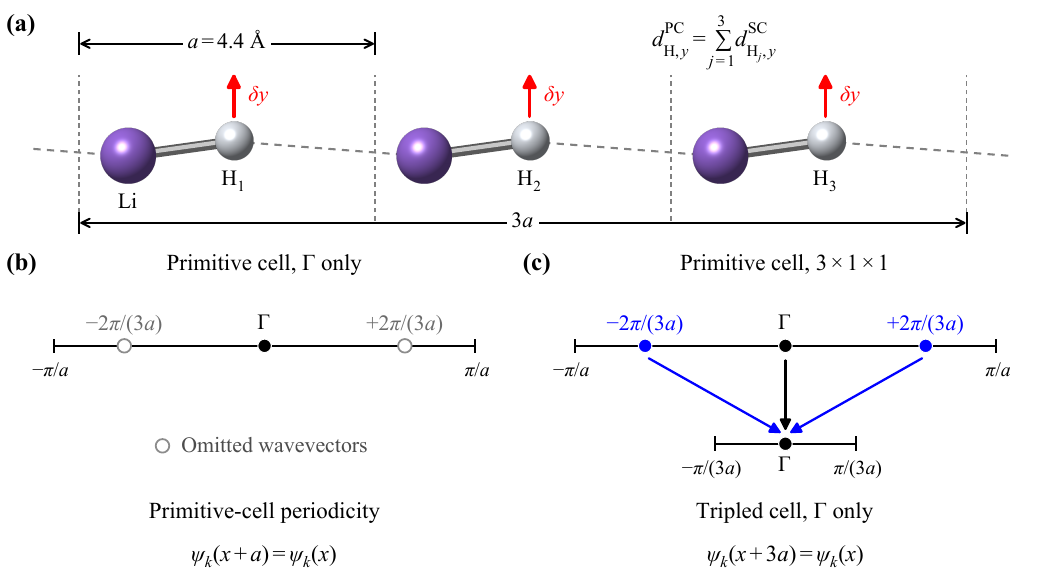}
\caption{Two representations of the LiH chain. (a) A displacement of H in the primitive cell (PC) moves all three H atoms in the supercell (SC) together, as shown in the \(xy\) projection. (b) Open circles mark the two wavevectors omitted at primitive-cell \(\Gamma\). (c) All three wavevectors fold to \(\Gamma\) in the tripled cell.}
\label{fig:periodicity}
\end{figure}

We compare a three-point primitive-cell calculation on a periodic LiH chain with a \(\Gamma\)-only calculation on its tripled supercell (Figure~\ref{fig:periodicity}c). With \(a=4.4\)~\AA{} the chain period and \(k\) the wavevector along the chain in inverse length units, the supercell boundary condition is \(\exp(3\iu ka)=1\). The three solutions in the primitive BZ are \(k=0,\pm 2\pi/(3a)\), precisely the points of the \(3\times1\times1\) mesh. Imposing periodicity over \(a\) instead retains only \(k=0\) (Figure~\ref{fig:periodicity}b).

\begin{samepage}
We selected the same \(S_1/S_2\) pair in the primitive \(\vQ=\mathbf 0\) sector and aligned the state phases in the two calculations. Moving one atom of the primitive cell moves its three images together, so the chain rule requires summing their supercell derivatives. After summation, the three-point primitive cell and the tripled \(\Gamma\) supercell give the same LDA/TDA norm, \(\|\vd_{12}\|_2=0.07732210\,a_0^{-1}\), with a maximum component difference of \(6.48\times10^{-11}\,a_0^{-1}\).

\end{samepage}
The two tests establish agreement for the states represented on each finite mesh.
A change of mesh can also change which states occupy a given position in the spectrum.

\FloatBarrier
\subsection{Identifying the coupled states across electronic meshes}
\label{sec:res-cbn}

Does the lowest singlet excitation in strained cubic BN (\textit{c}-BN) participate in a conical intersection?
We stretched the crystal by \(6\%\) along \([111]\), displaced the N sublattice by \(0.012\)~\AA{} along the same axis, and followed a small circular displacement perpendicular to it at the PBE/TDA level.
The lowest excited state \(S_1\) returns with the same sign at primitive-cell \(\Gamma\) and with the opposite sign on a \(3\times3\times3\) mesh, corresponding to Berry phases of \(0\) and \(\pi\), respectively.\cite{Mead1979,Berry1984}
For the latter mesh, the isolated \(S_1/S_2\) pair gives \(\left|\oint_{\mathcal C}\vd_{12}\cdot\dd\vR\right|=1.0003\pi\) in a continuous real gauge, consistent with the sign change expected around a simple two-state intersection.\cite{Yarkony1996,Taylor2024}

\begin{figure}[!htbp]
\centering
\includegraphics[width=.97\linewidth]{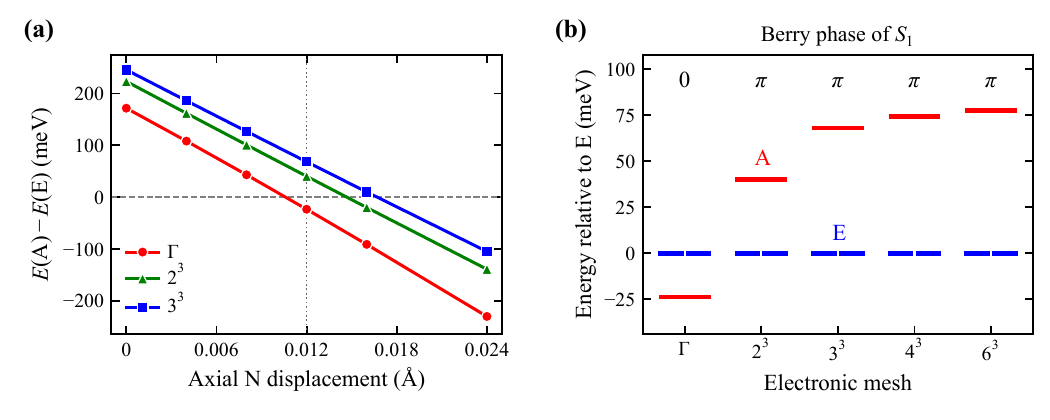}
\caption[]{
State ordering in strained \textit{c}-BN at the center of the loop.
(a) Separation of a nondegenerate level A from a doublet E as the N sublattice moves along the strain axis.
The vertical line marks the axial displacement used for the loop.
(b) Energies relative to E and the Berry phase of the lowest excited state on the same transverse loop for each \(n\times n\times n\) mesh.
}
\label{fig:cbn}
\end{figure}

Both meshes resolve a doublet E that splits linearly in two independent directions (SI, Section~\ref{sec:si-cbn}).
What changes is its position relative to a nondegenerate level A (Figure~\ref{fig:cbn}).
At \(\Gamma\), A lies \(23.57\)~meV below E, so the intersecting states are \(S_2/S_3\).
On the \(3^3\) and \(6^3\) meshes, A lies \(68.06\) and \(77.55\)~meV above E, respectively, placing the intersection on \(S_1/S_2\).
Thus the primitive-cell \(\Gamma\) calculation misses the involvement of the lowest excited state at this constrained geometry.
To isolate changes in the coupling itself, we next follow the same electronic states as the mesh is refined.

\FloatBarrier
\subsection{From the energy gap to directional couplings in a periodic LiH chain}
\label{sec:res-kconv}

We followed the two lowest singlet excitations of the LiH chain in Figure~\ref{fig:periodicity}a on \(\Gamma\)-centered \(n\times1\times1\) meshes using B3LYP/TDA.
The chain period was \(4.4\)~\AA{}, the transverse cell lengths were \(20\)~\AA{}, and the exchange cutoff was fixed at \(10\)~\AA{}.
After matching transition matrices across meshes (SI, Section~\ref{sec:si-lih}), we compared each vector \(\mathbf v=\vd_{12}\) or \(\mathbf h_{12}\) with its value on the 27-point reference mesh.
We remove the arbitrary relative phase before taking the norm of the difference,
\begin{equation}
 \epsilon_{\mathbf v}(n)=
 \min_\varphi\frac{\|e^{\iu\varphi}\mathbf v_n-\mathbf v_*\|_2}{\|\mathbf v_*\|_2}.
 \label{eq:vec-error}
\end{equation}
The asterisk denotes a finite reference mesh throughout.
We use \(1\%\) as an illustrative tolerance for mesh refinement at fixed numerical settings.

\begin{figure}[!htbp]
\centering
\includegraphics[width=\linewidth]{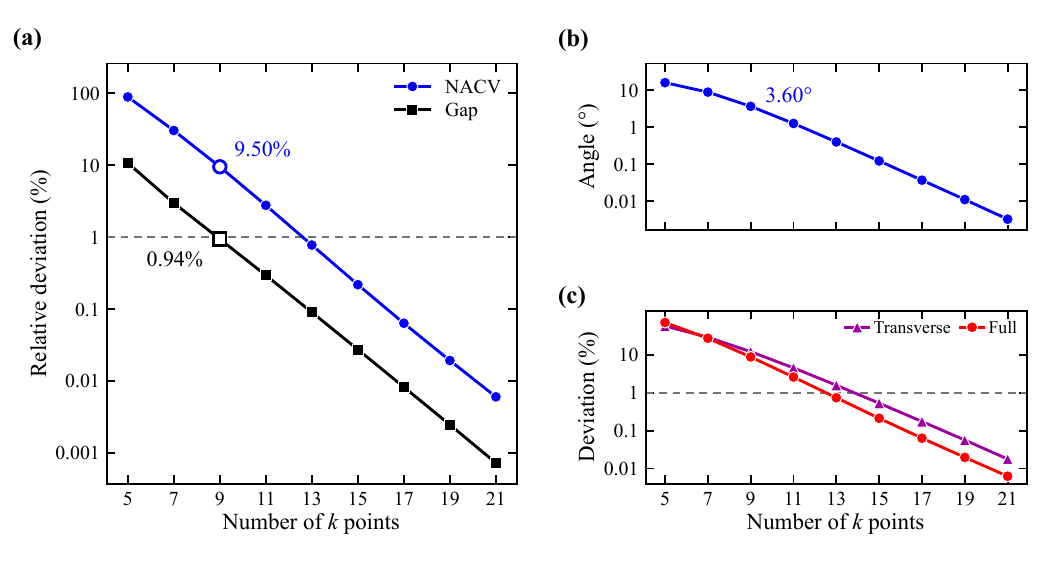}
\caption[]{
Convergence of the \(S_1/S_2\) coupling in the LiH chain relative to 27 points.
(a) Relative deviations of the gap and phase-aligned NACV.
(b) Angle between NACVs after phase alignment.
(c) Relative deviations of the full nonadiabatic force and its transverse projection at fixed center of mass.
Dashed horizontal lines mark \(1\%\).
}
\label{fig:lih}
\end{figure}

On the nine-point mesh both excitation energies are within \(0.13\%\) of their reference values.
Their gap is \(0.71994\)~eV, only \(0.94\%\) below the reference of \(0.72676\)~eV.
Yet the NACV differs by \(9.50\%\), with a \(6.93\%\) change in norm and a \(3.60^\circ\) change in direction (Figure~\ref{fig:lih}a,b).
The nonadiabatic force differs by \(8.77\%\), so the change in the gap accounts for only a small part of the discrepancy in \(\vd_{12}\).
Both vectors first fall within \(1\%\) of their references at 13 points.

How does the change in direction affect a particular displacement?
We displaced the two sublattices at fixed center of mass, changing \(\vR_{\mathrm H}-\vR_{\mathrm{Li}}\) by the same amount either along the chain or along the transverse offset of H from Li.
At 13 points the full force differs by \(0.74\%\) and the longitudinal projection by \(0.30\%\).
The smaller transverse projection is \(0.003689\) instead of \(0.003748\)~eV/\AA{}, an underestimate of \(1.57\%\) or \(5.9\times10^{-5}\)~eV/\AA{} (Figure~\ref{fig:lih}c).
At 15 points the transverse deviation falls to \(0.53\%\), so both projections now meet the same tolerance.

\FloatBarrier
\subsection{Near-degenerate excitations in monolayer \texorpdfstring{\hBN{}}{h-BN}}
\label{sec:res-hbn}

\begin{figure}[!htbp]
\centering
\includegraphics[width=.99\linewidth]{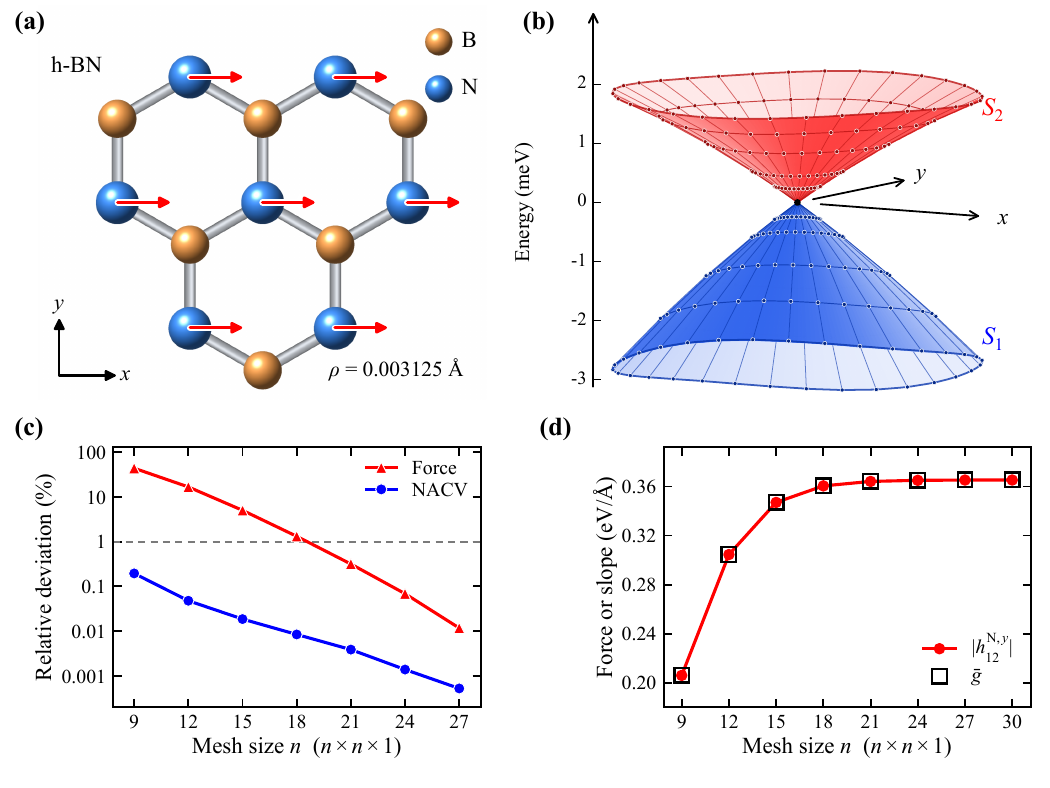}
\caption[]{
Distortion of the lowest singlet pair of monolayer \hBN{} at the B3LYP/TDA level.
(a) All N atoms move together along \(x\), with B fixed.
(b) Excitation energies \(\omega_1\) and \(\omega_2\) on a \(27\times27\times1\) mesh, measured from their mean at the symmetric structure.
The surfaces interpolate 161 geometries in the \(xy\) plane out to \(0.00625\)~\AA{}, with dots marking the calculated points on the visible faces.
(c) Full-vector deviations at \((\rho,0)\) relative to the \(30\times30\times1\) mesh.
(d) The tangential force component on N and the mean half-splitting slope \(\bar g\) from four displacements about the symmetric structure.
}
\label{fig:hbn}
\end{figure}

If the NACV has stabilized, how much can the interstate force still change?
We examined the lowest singlet pair of monolayer \hBN{} with B3LYP/TDA on \(\Gamma\)-centered \(n\times n\times1\) meshes with \(n=9,12,\ldots,30\).
All meshes include both \(\mathrm K\) and \(\mathrm K'\) and use the same layer repeat distance of \(18\)~\AA{} and exchange cutoff of \(9\)~\AA{}.
We tracked the two-dimensional subspace at the symmetric geometry and the individual states after displacing the N sublattice by \(\rho=0.003125\)~\AA{} along \(x\) (Figure~\ref{fig:hbn}a and SI, Section~\ref{sec:si-hbn}).
All comparisons of energies and couplings below refer to this same displaced geometry, where the two states are nondegenerate.

At \(n=12\), the full NACV differs by just \(0.048\%\) from the \(n=30\) reference, yet the interstate force differs by \(16.65\%\).
The gap is \(1.904\)~meV compared with \(2.284\)~meV on the reference mesh.
Even at \(n=18\), where both excitation energies agree with their reference values to within \(0.01\%\), their difference and the force each deviate by about \(1.31\%\).
The force deviation falls to \(0.316\%\) at \(n=21\) and \(0.012\%\) at \(n=27\).

The two sheets in Figure~\ref{fig:hbn}b separate approximately linearly with distance from the symmetric geometry.
At \(n=27\), the mean of \(\Delta\omega_{12}/(2r)\) over 32 directions varies by less than \(0.2\%\) across the five radii \(r\) (SI, Section~\ref{sec:si-hbn}).
The two principal half-splitting slopes are nearly equal, motivating the isotropic linear model\cite{Yarkony1996}
\begin{equation}
 H_{\mathrm{loc}}(x,y)=\bar E(x,y)\mathbf{1}
   +g\begin{pmatrix}x&y\\y&-x\end{pmatrix},
 \qquad g>0 ,
 \label{eq:local}
\end{equation}
where \(x\) and \(y\) are Cartesian displacements of the N sublattice in a fixed two-state basis.
The eigenvalues split by \(2g\sqrt{x^2+y^2}\), while the eigenvectors rotate through half the polar angle of the displacement.
At \((\rho,0)\) an infinitesimal transverse step \(\dd y\) changes that angle of the eigenvectors by \(\dd y/(2\rho)\).
The model therefore gives
\begin{equation}
 \Delta\omega_{12}=2g\rho,\qquad
 |d_{12}^{\mathrm N,y}|=\frac{1}{2\rho},\qquad
 |h_{12}^{\mathrm N,y}|=g .
 \label{eq:tangent}
\end{equation}
Changing \(g\) changes the splitting and the tangential force while leaving the tangential NACV unchanged at fixed radius.

At our chosen radius, \(1/(2\rho)=160\)~\AA\(^{-1}\).
The calculated \(|d_{12}^{\mathrm N,y}|\) changes from \(159.949\) to \(159.933\)~\AA\(^{-1}\) between \(n=12\) and \(30\).
Over the same interval \(|h_{12}^{\mathrm N,y}|\) rises from \(0.30449\) to \(0.36531\)~eV/\AA{}, closely following the mean half-splitting slope, which rises from \(0.30460\) to \(0.36547\)~eV/\AA{} (Figure~\ref{fig:hbn}d).
The same trend is already present in the excitation energies at the two displacements along \(y\), for which no analytic gradients were evaluated (SI, Section~\ref{sec:si-thresholds}).

\FloatBarrier
\subsection{What controls the coupling along a lattice distortion?}
\label{sec:projection}

The two examples suggest different reasons why a projected coupling can be sensitive to the electronic mesh.
To distinguish them, consider a fixed, nonzero Cartesian displacement pattern \(\mathbf u\) and write \(\Delta=\omega_2-\omega_1>0\) and \(D=\|\vd_{12}\|_2\).
For \(D>0\), we can express the projected force as a product of three mesh-dependent factors,
\begin{equation}
 H_{\mathbf u}=|\mathbf u^{\mathsf T}\mathbf h_{12}|
     =\|\mathbf u\|_2\,\Delta D\,c_{\mathbf u},
 \qquad
 c_{\mathbf u}=\frac{|\mathbf u^{\mathsf T}\vd_{12}|}{\|\mathbf u\|_2 D}.
 \label{eq:projection}
\end{equation}
The dimensionless factor \(c_{\mathbf u}\) measures how closely the NACV aligns with the displacement and is independent of the phases of both states.
For a zone-center phonon, choosing \(\mathbf u\) as its zero-point displacement gives the magnitude of the off-diagonal exciton--phonon matrix element in the chosen normalization.\cite{Liu2023}
Here \(\mathbf u\) gives the dimensionless Cartesian displacements per unit change in the Li--H separation along the chosen direction or in the N sublattice coordinate.

\begin{table}[!htbp]
\centering\small
\caption[]{
Signed deviations \(100(X_n/X_*-1)\) in percent for the factors in eq~\ref{eq:projection} and the projected force.
The transverse LiH displacement and the N displacement along \(y\) in \hBN{} use the 27-point and \(30\times30\) references, respectively.
The three ratios multiply, so their percentage deviations need not sum to the last column.
}
\label{tab:projection}
\begin{tabular*}{.95\linewidth}{@{\extracolsep{\fill}}lrrrrr@{}}
\toprule
System & \(n\) & \(\Delta\) & \(D\) & \(c_{\mathbf u}\) & \(H_{\mathbf u}\)\\
\midrule
LiH & 9 & \(-0.937\) & \(+6.929\) & \(-16.984\) & \(-12.065\) \\
 & 13 & \(-0.090\) & \(+0.360\) & \(-1.837\) & \(-1.572\) \\
 & 15 & \(-0.027\) & \(+0.060\) & \(-0.561\) & \(-0.528\) \\
\addlinespace[3pt]
\hBN{} & 12 & \(-16.657\) & \(+0.00773\) & \(+0.00191\) & \(-16.649\) \\
 & 18 & \(-1.315\) & \(+0.00109\) & \(+0.00026\) & \(-1.313\) \\
 & 21 & \(-0.316\) & \(+0.00042\) & \(+0.00009\) & \(-0.316\) \\
\bottomrule

\end{tabular*}
\end{table}

In LiH at 13 points, the NACV norm is \(0.36\%\) too large but its alignment with the transverse displacement is \(1.84\%\) too small relative to the reference (Table~\ref{tab:projection}).
The change in norm partly compensates for the rotation, leaving a \(1.57\%\) underestimate of the transverse coupling.
In \hBN{} at \(n=12\), both \(D\) and \(c_{\mathbf u}\) are within \(0.01\%\) of their reference values.
The \(16.65\%\) underestimate of the tangential force follows almost entirely from the error in the splitting.

We tested two other sources of numerical error on 11 meshes (SI, Section~\ref{sec:si-thresholds}).
We tightened the orbital response tolerance by a factor of 100 in one test and disabled screening of the exchange derivative blocks in the other.
Neither test changed which of the sampled meshes met the \(1\%\) criterion for the projected force.
Removing derivative screening raised the transverse LiH force by about \(2.46\times10^{-5}\)~eV/\AA{} on both the 13- and 27-point meshes.
The similar shifts left the mesh deviation nearly unchanged, from \(1.57\%\) to \(1.56\%\), even though the 27-point projection itself changed by \(0.66\%\).
A mesh comparison alone would miss this shift.

\section{Conclusions}

We derived analytic multi-\(\vk\) NACVs between periodic LR-TDDFT excited states in the TDA using numerical atomic orbitals.
The formulation combines the motion of a nonorthogonal basis with the coupled response of Bloch orbitals for excitations and perturbations of zero crystal momentum.
Finite differences verify the Cartesian components, and summing equivalent derivatives in a commensurate supercell reproduces the primitive-cell result.

The order of the low-lying states in strained \textit{c}-BN illustrates why electronic states must be identified before comparing their couplings.
For a fixed pair of states, the force projected onto a distortion depends on the energy splitting, the NACV norm, and the orientation of the NACV relative to that distortion.
The orientation limits convergence of the weak transverse coupling in LiH, whereas the splitting limits convergence of the tangential coupling in \hBN{}.
We therefore recommend tracking the same states across meshes and testing the projection of interest directly.
For weak couplings, an absolute change under tighter numerical settings can remain appreciable even after the relative mesh deviation has become small.
These checks quantify numerical sensitivity within the chosen TDDFT approximation.
The accuracy of the electronic structure model and of any phonon modes used for projection requires separate validation.

\section*{Data Availability Statement}
The Supporting Information gives the geometries, numerical settings, and convergence tests.
The numerical data for the finite-difference tests, energy scans, and mesh comparisons accompany this article in machine-readable form.

\section*{Supporting Information}
Derivations, computational settings, state tracking, derivative verification, and convergence tests (PDF)

Cartesian couplings, energy scans, mesh comparisons, and numerical sensitivity tests (CSV files with a data dictionary)

\section*{Acknowledgments}
The National Key Research and Development Program of China (2023YFA1507000), the National Science Foundation of China (8200906190) and the Li Ge-Zhao Ning Youth Research Foundation (LGZNQN202403) supported this work. Computations were performed on the high-performance computing platform of Peking University.

\bibliographystyle{unsrtnat}
\bibliography{references}

\clearpage
\appendix
\renewcommand{\thesection}{S\arabic{section}}
\renewcommand{\thetable}{S\arabic{table}}
\renewcommand{\thefigure}{S\arabic{figure}}
\renewcommand{\theequation}{S\arabic{equation}}
\renewcommand{\theHsection}{S\arabic{section}}
\renewcommand{\theHtable}{S\arabic{table}}
\renewcommand{\theHfigure}{S\arabic{figure}}
\renewcommand{\theHequation}{S\arabic{equation}}
\setcounter{table}{0}
\setcounter{figure}{0}
\setcounter{equation}{0}

\begin{center}
{\Large\textbf{Supporting Information}}\\[6pt]
{\large \PaperTitle}
\end{center}
\vspace{6pt}

\section{Mesh weights and determinant derivatives}
\label{sec:si-weights}

\subsection{Normalization in a finite crystal}
Let \(\mathcal{K}\) be an unreduced uniform mesh of \(N_k\) fractional wavevectors with equal weights \(w_\vk=1/N_k\). We use the corresponding Born--von Karman crystal of \(N_k\) primitive cells, indexed by lattice translations \(\vT\) in lattice coordinates. We normalize the Bloch orbitals \(\phi_{p\vk\sigma}\) over one cell and use \(\psi_{p\vk\sigma}=N_k^{-1/2}\phi_{p\vk\sigma}\) in crystal-normalized determinants. Here \(p,q\) denote general bands, \(i,j\) occupied bands, \(a,b\) virtual bands, and \(\sigma,\tau\) collinear spin channels. The ground-state spin density in the primitive cell is
\begin{equation}
 n_\sigma(\vr)
 = \sum_{\vk\in\mathcal{K}}\sum_{i} w_\vk \lvert\phi_{i\vk\sigma}(\vr)\rvert^2,
 \qquad w_\vk = \frac{1}{N_k}.
 \label{eq:gs-density}
\end{equation}
Define the cell-periodic transition density \(t_{ai\vk\sigma}(\vr)=\phi^*_{i\vk\sigma}(\vr)\phi_{a\vk\sigma}(\vr)\). For a semilocal functional, the TDA matrix in canonical orbitals at the reference geometry is
\begin{equation}
 \mA_{ai\vk\sigma,bj\vk'\tau}
 = \delta_{\vk\vk'}\delta_{\sigma\tau}\delta_{ab}\delta_{ij}
   (\varepsilon_{a\vk\sigma}-\varepsilon_{i\vk\sigma})
   + \sqrt{w_\vk w_{\vk'}}\,
     \langle t_{ai\vk\sigma}\vert f_{\Hxc}^{\sigma\tau}\vert t_{bj\vk'\tau}\rangle_{\cell},
 \label{eq:casida-blocks}
\end{equation}
where \(\varepsilon_{p\vk\sigma}\) are KS eigenvalues and \(f_{\Hxc}^{\sigma\tau}=f_{\mathrm H}+f_{\xc}^{\sigma\tau}\) is the Hartree and exchange--correlation kernel. The brackets denote integration over the primitive cell with the periodic kernel. For a closed-shell reference, symmetric and antisymmetric combinations of the two spin channels give the singlet and triplet kernels \(f_{\Hxc}^{\uparrow\uparrow}\pm f_{\Hxc}^{\uparrow\downarrow}\), respectively. The Hartree contributions cancel in the triplet channel.
The density of a single occupied orbital in the finite crystal is \(\lvert\phi_{i\vk\sigma}(\vr)\rvert^2/N_k\). Summing over occupied states gives the factor \(w_\vk\) in eq~\ref{eq:gs-density}. For a vertical excitation the Bloch phases cancel in the transition density. Each crystal-normalized transition density contributes \(t_{ai\vk\sigma}/N_k\). After folding the kernel over source cells, the integral over the target crystal gives \(N_k\) identical cell integrals. The two orbital pairs therefore contribute a net weight \(N_k/N_k^2=\sqrt{w_\vk w_{\vk'}}\),
\begin{equation}
 K_{ai\vk\sigma,bj\vk'\tau}=
 \sqrt{w_\vk w_{\vk'}}\,
 \langle t_{ai\vk\sigma}\vert f_{\Hxc}^{\sigma\tau}\vert t_{bj\vk'\tau}\rangle_{\cell}.
\end{equation}
This convention absorbs the weights into the kernel and leaves the Euclidean normalization of the TDA eigenvectors unchanged.

\subsection{Projection onto the space of single excitations}
Within the reference orbital space the orbital connection has the one-body representation
\[\widehat g^\xi=\sum_{pq\vk\sigma}g^\xi_{pq,\vk\sigma}\hat c^\dagger_{p\vk\sigma}\hat c_{q\vk\sigma}.\]
For a perturbation that preserves \(\vk\) and spin, its commutator with an excitation operator is
\begin{equation}
 [\widehat{g}^\xi,\hat{c}^\dagger_{b\vk'\tau}\hat{c}_{j\vk'\tau}]
 = \sum_p g^\xi_{pb,\vk'\tau}\hat{c}^\dagger_{p\vk'\tau}\hat{c}_{j\vk'\tau}
   - \sum_q g^\xi_{jq,\vk'\tau}\hat{c}^\dagger_{b\vk'\tau}\hat{c}_{q\vk'\tau}.
\end{equation}
The derivative of the reference determinant contributes \(g^\xi_{\mathrm{ref}}=\sum_{\vk''\eta}\sum_{\ell\in\mathrm{occ}}g^\xi_{\ell\ell,\vk''\eta}\) to the diagonal. Projection onto the singly excited determinants gives
\begin{equation}
 \mG^\xi_{ai\vk\sigma,bj\vk'\tau}
 = \delta_{\vk\vk'}\delta_{\sigma\tau}
   \left(\delta_{ij}g^\xi_{ab,\vk\sigma}-\delta_{ab}g^\xi_{ji,\vk\sigma}
        +\delta_{ab}\delta_{ij}g^\xi_{\mathrm{ref}}\right).
\end{equation}
For distinct eigenstates the reference term vanishes by orthogonality. In the frame defined after eq~\ref{eq:orb-conn}, the occupied--occupied and virtual--virtual blocks of \(\mg^\xi\) equal the corresponding blocks of \(\widetilde{\mS}^{\mathrm A,\xi}\). Contracting them with the two amplitude vectors yields the trace in eq~\ref{eq:etf-split}.

\section{Orbital response and adjoint equations}
\label{sec:si-cpks}

\subsection{Orbital and density derivatives}
We use cell-normalized basis functions \(\bar\chi_{\mu\vk}=\sqrt{N_k}\chi_{\mu\vk}\) and suppress spin and wavevector indices within one block. The superscript \(\xi,0\) denotes a derivative evaluated at \(\muv^\xi=\mathbf 0\). Equation~\ref{eq:orb-conn} gives
\begin{equation}
 \phi_p^\xi=\phi_p^{\xi,0}+\sum_q\phi_q U_{qp}^\xi,\qquad
 \phi_p^{\xi,0}=\sum_\mu\bar\chi^\xi_\mu C_{\mu p}
 -\tfrac12\sum_q\phi_q\widetilde S^\xi_{qp}.
\end{equation}
The spin-density response follows by differentiation,
\begin{equation}
\begin{aligned}
 n^\xi_\sigma&=n^{\xi,0}_\sigma+\delta n_\sigma[\muv^\xi],\\
 n^{\xi,0}_\sigma&=2\operatorname{Re}\sum_{\vk i}w_\vk\phi^*_{i\vk\sigma}\phi^{\xi,0}_{i\vk\sigma},\qquad
 \delta n_\sigma[\muv]=2\operatorname{Re}\sum_{\vk ai}w_\vk t_{ai\vk\sigma}u_{ai\vk\sigma}.
\end{aligned}
\end{equation}
For hybrid functionals the exchange response also requires the derivative of the occupied density matrix \(\mP=\mC_{\mathrm o}\mC_{\mathrm o}^\dagger\). Using \(\mC_{\mathrm v}\) for the virtual orbitals and \(\widetilde{\mS}^\xi_{:,\mathrm o}\) for the occupied columns, we obtain
\begin{equation}
 \mP^{\xi,0}=-\tfrac12(\mC\widetilde{\mS}^\xi_{:,\mathrm o}\mC_{\mathrm o}^\dagger+\mathrm{h.c.}),
 \qquad
 \delta\mP[\muv]=\mC_{\mathrm v}\muv\mC_{\mathrm o}^\dagger+\mathrm{h.c.}
\end{equation}
Let \(\mF^{\xi,\mathrm{fix}}_{\AO}\) contain the integral derivatives at fixed density and fixed AO density matrix. With \(\delta\mF^{\MO,\mathrm{x}}[\mP']\) denoting the exchange response to an AO density variation \(\mP'\), the derivative of the KS matrix is
\begin{equation}
\begin{aligned}
 (\mF^{\MO})^\xi={}&\mC^\dagger\mF^{\xi,\mathrm{fix}}_{\AO}\mC
    +[\mF^{\MO},\mU^\xi]-\tfrac12\{\widetilde{\mS}^\xi,\mF^{\MO}\}\\
 &+\mV^{\MO}[n^\xi]
    +\delta\mF^{\MO,\mathrm{x}}[\mP^{\xi,0}+\delta\mP[\muv^\xi]] .
\end{aligned}
\end{equation}
In eq~\ref{eq:cpks} the last exchange term uses the shorthand \(\delta\mF^{\MO,\mathrm{x}}[\muv]=\delta\mF^{\MO,\mathrm{x}}[\delta\mP[\muv]]\). At the canonical reference the commutator produces the orbital energy differences. The remaining terms independent of \(\muv^\xi\) give
\begin{equation}
 b^\xi_{ai}=
 \Bigl[\mC^\dagger\mF^{\xi,\mathrm{fix}}_{\AO}\mC
 -\tfrac12\{\widetilde{\mS}^\xi,\mF^{\MO}\}
 +\mV^{\MO}[n^{\xi,0}]
 +\delta\mF^{\MO,\mathrm{x}}[\mP^{\xi,0}]\Bigr]_{ai}.
 \label{eq:si-cpks-rhs}
\end{equation}

\subsection{Self-adjointness on a uniform mesh}
For two complex virtual--occupied arrays \(\muv_1,\muv_2\) with common weight \(w=1/N_k\), the induced semilocal potential satisfies
\begin{equation}
\begin{aligned}
 \langle\muv_2,\mathcal L_{\Hxc}\muv_1\rangle_{\mathbb R}
 &=\operatorname{Re}\sum_{\vk\sigma ai}u^*_{2,ai\vk\sigma}
 \langle\phi_{a\vk\sigma}\vert\sum_\tau f_{\Hxc}^{\sigma\tau}\delta n_\tau[\muv_1]\vert\phi_{i\vk\sigma}\rangle_{\cell}\\
 &=\frac{1}{2w}\sum_{\sigma\tau}
 \langle\delta n_\sigma[\muv_2]\vert f_{\Hxc}^{\sigma\tau}\vert\delta n_\tau[\muv_1]\rangle_{\cell}.
\end{aligned}
\end{equation}
This expression is symmetric under interchange of the two arrays because the density variations are real and the kernel is Hermitian. The diagonal orbital energies are real. Exchange reciprocity under \(\vk\leftrightarrow\vk'\) and the common weight make the exchange contribution symmetric in the same real inner product. Together these properties establish the self-adjointness used in eq~\ref{eq:zvector}.

\subsection{Ground-to-excited couplings}
For a spin-resolved amplitude vector \(\mX^J\), eq~\ref{eq:s0-nac} gives \(d^{\ETF,\xi}_{0J}=-(\muv^\xi)^\dagger\mX^J\). Its two real components can be evaluated by solving
\begin{equation}
 \mathcal L\mz_R=\mX^J,\qquad \mathcal L\mz_I=-\iu\mX^J,\qquad
 d^{\ETF,\xi}_{0J}=\langle\mz_R,\mb^\xi\rangle_{\mathbb R}
                 +\iu\langle\mz_I,\mb^\xi\rangle_{\mathbb R}.
\end{equation}
The signs follow from \(\mathcal L\muv^\xi=-\mb^\xi\) and \(\operatorname{Im}z=\operatorname{Re}(-\iu z)\). Adding the overlap term in eq~\ref{eq:s0-nac} gives the full coupling. Only the real equation is needed for real orbitals and real amplitudes at \(\Gamma\).

\subsection{Localized resolution of the identity for exchange}
\label{sec:si-ri-exx}
For fixed trial amplitudes define \(\mathbf T_{\vk\sigma}=\mC_{\mathrm v,\vk\sigma}\mY_{\vk\sigma}\mC_{\mathrm o,\vk\sigma}^\dagger\). Let \(\mathcal E_{\vk\vk'}\) denote the signed exchange map, with the exchange fraction \(\alpha_{\mathrm x}\) factored out. Differentiating its quadratic form and using exchange reciprocity gives
\begin{equation}
\begin{aligned}
 q^\xi_{\mathrm{x}}(\mY)
 &=\alpha_{\mathrm{x}}\operatorname{Re}\sum_{\vk\vk'\sigma}\sqrt{w_\vk w_{\vk'}}
    \Bigl\{\tr\!\bigl[\mathbf T^\dagger_{\vk\sigma}\mathcal E^\xi_{\vk\vk'}[\mathbf T_{\vk'\sigma}]\bigr]\\
 &\hspace{36mm}+2\tr\!\bigl[(\mathbf T^\xi_{\vk\sigma})^\dagger\mathcal E_{\vk\vk'}[\mathbf T_{\vk'\sigma}]\bigr]\Bigr\}.
\end{aligned}
\end{equation}
The first term contains derivatives of the two fitting coefficient vectors and the Coulomb matrix in the auxiliary basis.\cite{LinForce2025}
\begin{equation}
\begin{aligned}
 \partial_\xi(\mathbf c_{\mu\nu}^\dagger\mathbf V\mathbf c_{\lambda\eta})
 &= (\partial_\xi\mathbf c_{\mu\nu})^\dagger\mathbf V\mathbf c_{\lambda\eta}
 +\mathbf c_{\mu\nu}^\dagger(\partial_\xi\mathbf V)\mathbf c_{\lambda\eta}\\
 &\quad+\mathbf c_{\mu\nu}^\dagger\mathbf V(\partial_\xi\mathbf c_{\lambda\eta}).
\end{aligned}
\label{eq:ri-derivative}
\end{equation}
The vector \(\mathbf c\) contains the coefficients that fit an NAO product using auxiliary functions on the two atomic centers. The second term in \(q^\xi_{\mathrm{x}}\) differentiates the occupied and virtual KS orbital coefficients. The exchange contribution to the orbital response uses the ground-state density weights,
\begin{equation}
 \delta\mF^{\MO,\mathrm{x}}_{\mathrm{vo},\vk\sigma}[\muv]
 =\alpha_{\mathrm{x}}\mC_{\mathrm v,\vk\sigma}^\dagger
 \left(\sum_{\vk'}w_{\vk'}\mathcal E_{\vk\vk'}[\delta\mP_{\vk'\sigma}[\muv]]\right)
 \mC_{\mathrm o,\vk\sigma}.
\end{equation}

\section{Computational settings and model geometries}
\label{sec:si-inputs}

\subsection{Electronic structure and coordinates}
We used SG15 optimized norm-conserving Vanderbilt pseudopotentials\cite{Schlipf2015} and the full occupied and virtual spaces of the NAO basis. Table~\ref{tab:si-four-xc} lists the settings for Table~\ref{tab:dft-fd}. In the basis labels below, each coefficient is the number of radial functions of a given angular momentum.
\begin{table}[htbp]
\centering
\caption{Default real-space grids and orbital counts for the FD tests. Molecular LiH with B3LYP used \(150\) Ry and \(192^3\) grid points. MgO used \(64^3\) points for B3LYP and for the eight-point LDA calculation. Occupations for spin-polarized systems are given separately for spin up and spin down.}
\label{tab:si-four-xc}
\small
\begin{tabular}{@{}llrrrl@{}}
\toprule
System & Radial functions & NAOs & Occupied & Cutoff (Ry) & Grid\\
\midrule
LiH & Li \(4s1p\), H \(2s1p\) & 12 & 2 & 100 & \(144^3\)\\
NH & N \(2s2p1d\), H \(2s1p\) & 18 & \(4,2\) & 100 & \(144^3\)\\
MgO & Mg \(4s2p1d\), O \(2s2p1d\) & 28 & 8 & 200 & \(48^3\)\\
MnO & Mn \(4s2p2d1f\), O \(2s2p1d\) & 80 & \(21,21\) & 200 & \(72^3\)\\
\bottomrule
\end{tabular}
\end{table}

Both molecular cells are cubes of side \(12\) \AA. The Cartesian coordinates in \AA{} are Li \((5.20,5.88,5.90)\) and H \((6.77,6.10,6.04)\) for LiH, and N \((5.30,5.86,5.90)\) and H \((6.31568664,6.03266673,6.01172553)\) for triplet NH (\(M_S=1\)).

For MgO the lattice vectors in units of \(8a_0\) are \((0,0.50,0.51)\), \((0.49,0,0.50)\), and \((0.50,0.50,0)\). Mg is at \((0.94725,0.88410,0.82095)\) \AA{} and the Cartesian displacement from Mg to O is \(8a_0(0.50,0.5075,0.515)\). For MnO the lattice vectors are the three distinct permutations of \((4.44,2.22,2.22)\) \AA. The two antiparallel Mn sites have fractional coordinates \((0.043,0.047,0.055)\) and \((0.543,0.547,0.555)\). The two O sites are at \((0.797,0.800,0.804)\) and \((0.293,0.297,0.305)\).

\section{Verification of the Cartesian derivatives}
\subsection{Finite differences of determinant overlaps}
\label{sec:si-fd}
At two geometries \(L\) and \(R\), form the orbital overlap \(\mM^{LR}_{\vk\sigma}=(\mC^L_{\vk\sigma})^\dagger\mS^{LR}_{\vk}\mC^R_{\vk\sigma}\) from the cross-geometry basis overlap \(\mS^{LR}_\vk\). For an excitation index \(p=(a,i,\vk,\sigma)\), let \(\mathcal O^L_{p,\vk'\tau}\) be the ordered occupied list of its determinant in block \((\vk',\tau)\). The auxiliary-state overlap is
\begin{equation}
 \braket{\Psi_I^L}{\Psi_J^R}
 =\sum_{p,q}(X^{I,L}_p)^*X^{J,R}_q
   \prod_{\vk'\tau}\det\mM^{LR}_{\vk'\tau}
       [\mathcal O^L_{p,\vk'\tau},\mathcal O^R_{q,\vk'\tau}].
 \label{eq:det-overlap}
\end{equation}
The product includes spectator blocks, and the sum retains terms in which the two promotions occur at different wavevectors. We matched the displaced states by overlap magnitude and chose phases that make the diagonal overlaps with the reference real and positive.

We combined these overlaps as in eq~\ref{eq:fd-ref}.
We used \(s=0.0025\,a_0\) and compared the estimates at \(s\) and \(2s\). For the \(x\) and \(y\) components of the second O atom in the \(\Gamma\)-point MnO/B3LYP test we halved \(s\). To obtain the ETF reference, we subtracted the fixed-coefficient determinant contribution evaluated from the antisymmetrized cross-geometry basis overlap derivative with step \(5\times10^{-5}\,a_0\).

For each \(q\in\{d,d^{\ETF},h,h^{\ETF}\}\) we used the componentwise criterion
\begin{equation}
 \tau(q)=\epsilon_{\mathrm{abs}}+0.01\,|q_{\mathrm{FD}}|,\qquad
 r(q)=|q_{\mathrm{an}}-q_{\mathrm{FD}}|/\tau(q)\leq 1.
 \label{eq:fd-tol}
\end{equation}
The absolute tolerances were \(2\times10^{-4}\,a_0^{-1}\) for \(d\) and \(d^{\ETF}\), and \(2\times10^{-6}\,\mathrm{Ry}/a_0\) for \(h\) and \(h^{\ETF}\). Successive extrapolations were required to agree within \(\tau/2\). The largest \(r\) was \(0.8592\) and the largest change between extrapolations was \(0.432\tau\) to three decimals.

\begin{table}[htbp]
\centering
\caption{States and additional FD comparisons for Table~\ref{tab:dft-fd}. State labels denote energy ranks within each calculation. The three error columns give the largest absolute component discrepancies in \(a_0^{-1}\) for \(d^{\ETF}\) and \(\mathrm{Ry}/a_0\) for the two nonadiabatic forces. The last column is the maximum of eq~\ref{eq:fd-tol} over all four quantities and all components.}
\label{tab:si-four-xc-errors}
\footnotesize
\setlength{\tabcolsep}{4pt}
\begin{tabular}{@{}llccrrrrr@{}}
\toprule
System & XC & Mesh & \(I,J\) & Gap (eV) & \(\delta d^{\ETF}\) & \(\delta h\) & \(\delta h^{\ETF}\) & \(r_{\max}\)\\
\midrule
LiH & LDA & \(\Gamma\) & 1, 4 & 7.58101 & \(9.37\times 10^{-7}\) & \(5.22\times 10^{-7}\) & \(5.22\times 10^{-7}\) & 0.1119 \\
 &  & \(2\times1\times1\) & 2, 8 & 7.58101 & \(9.37\times 10^{-7}\) & \(5.22\times 10^{-7}\) & \(5.22\times 10^{-7}\) & 0.1119 \\
 & PBE & \(\Gamma\) & 1, 5 & 12.25910 & \(3.30\times 10^{-5}\) & \(2.97\times 10^{-5}\) & \(2.97\times 10^{-5}\) & 0.1827 \\
 &  & \(2\times1\times1\) & 2, 10 & 12.25910 & \(3.30\times 10^{-5}\) & \(2.97\times 10^{-5}\) & \(2.97\times 10^{-5}\) & 0.1827 \\
 & B3LYP & \(\Gamma\) & 1, 4 & 7.49308 & \(1.65\times 10^{-5}\) & \(9.08\times 10^{-6}\) & \(9.08\times 10^{-6}\) & 0.3265 \\
 &  & \(2\times1\times1\) & 1, 7 & 7.49308 & \(1.65\times 10^{-5}\) & \(9.08\times 10^{-6}\) & \(9.08\times 10^{-6}\) & 0.3265 \\
\addlinespace[3pt]
NH & LDA & \(\Gamma\) & 6, 9 & 7.79707 & \(3.72\times 10^{-5}\) & \(2.13\times 10^{-5}\) & \(2.13\times 10^{-5}\) & 0.6530 \\
 &  & \(2\times1\times1\) & 12, 17 & 7.79707 & \(3.72\times 10^{-5}\) & \(2.13\times 10^{-5}\) & \(2.13\times 10^{-5}\) & 0.6530 \\
 & PBE & \(\Gamma\) & 1, 2 & 0.02538 & \(5.65\times 10^{-5}\) & \(1.05\times 10^{-7}\) & \(1.05\times 10^{-7}\) & 0.0374 \\
 &  & \(2\times1\times1\) & 1, 2 & 0.02538 & \(5.65\times 10^{-5}\) & \(1.05\times 10^{-7}\) & \(1.05\times 10^{-7}\) & 0.0374 \\
 & B3LYP & \(\Gamma\) & 2, 6 & 8.91964 & \(4.82\times 10^{-5}\) & \(3.16\times 10^{-5}\) & \(3.16\times 10^{-5}\) & 0.1405 \\
 &  & \(2\times1\times1\) & 2, 10 & 8.91964 & \(4.82\times 10^{-5}\) & \(3.16\times 10^{-5}\) & \(3.16\times 10^{-5}\) & 0.1405 \\
\addlinespace[3pt]
MgO & LDA & \(\Gamma\) & 1, 2 & 0.10567 & \(9.38\times 10^{-4}\) & \(7.28\times 10^{-6}\) & \(7.28\times 10^{-6}\) & 0.4076 \\
 &  & \(2\times2\times2\) & 1, 2 & 0.12571 & \(1.32\times 10^{-3}\) & \(1.22\times 10^{-5}\) & \(1.22\times 10^{-5}\) & 0.8228 \\
 & PBE & \(\Gamma\) & 1, 2 & 0.09547 & \(1.90\times 10^{-5}\) & \(1.33\times 10^{-7}\) & \(1.33\times 10^{-7}\) & 0.0038 \\
 &  & \(2\times2\times2\) & 1, 2 & 0.12205 & \(1.29\times 10^{-3}\) & \(1.15\times 10^{-5}\) & \(1.15\times 10^{-5}\) & 0.8592 \\
 & B3LYP & \(\Gamma\) & 1, 2 & 0.08914 & \(8.58\times 10^{-6}\) & \(5.62\times 10^{-8}\) & \(5.62\times 10^{-8}\) & 0.0026 \\
 &  & \(2\times2\times2\) & 1, 2 & 0.10916 & \(1.64\times 10^{-3}\) & \(1.31\times 10^{-5}\) & \(1.31\times 10^{-5}\) & 0.8454 \\
\addlinespace[3pt]
MnO & LDA & \(\Gamma\) & 1, 4 & 0.09980 & \(7.39\times 10^{-5}\) & \(5.42\times 10^{-7}\) & \(5.42\times 10^{-7}\) & 0.2157 \\
 &  & \(2\times2\times2\) & 1, 4 & 0.14156 & \(4.48\times 10^{-5}\) & \(4.66\times 10^{-7}\) & \(4.66\times 10^{-7}\) & 0.0234 \\
 & PBE & \(\Gamma\) & 1, 4 & 0.11888 & \(5.02\times 10^{-4}\) & \(4.39\times 10^{-6}\) & \(4.39\times 10^{-6}\) & 0.0333 \\
 &  & \(2\times2\times2\) & 1, 4 & 0.15237 & \(9.51\times 10^{-5}\) & \(1.07\times 10^{-6}\) & \(1.07\times 10^{-6}\) & 0.0487 \\
 & B3LYP & \(\Gamma\) & 1, 4 & 0.34373 & \(2.00\times 10^{-4}\) & \(5.05\times 10^{-6}\) & \(5.05\times 10^{-6}\) & 0.0075 \\
 &  & \(2\times2\times2\) & 1, 4 & 0.19599 & \(3.88\times 10^{-4}\) & \(5.59\times 10^{-6}\) & \(5.59\times 10^{-6}\) & 0.1304 \\
\bottomrule

\end{tabular}
\end{table}

\subsection{Additional checks}
For an additional three-dimensional LiH test the lattice vectors in \AA{} were \((4.8,0,0)\), \((0.22,5.2,0)\), and \((0.31,0.38,5.5)\). Li and H were at \((1.09,1.21,1.47)\) and \((2.49,1.75,1.80)\) \AA{}, respectively. We used a \(64\times72\times80\) grid and a \(100\) Ry cutoff. Table~\ref{tab:si-components} compares individual components on denser three-dimensional meshes.

\begin{table}[htbp]
\centering
\caption{Absolute differences between analytic and FD components of the full NACV in \(a_0^{-1}\) for PBE/TDA on \(3\times3\times3\) meshes. Atom 1 is Li or Mg and atom 2 is H or O.}
\label{tab:si-components}
\small
\begin{tabular}{lrr}
\toprule
Component & Triclinic LiH & Distorted MgO\\
\midrule
Atom 1 \(x\) & \(3.39\times 10^{-6}\) & \(1.32\times 10^{-3}\) \\
Atom 1 \(y\) & \(1.28\times 10^{-5}\) & \(5.34\times 10^{-4}\) \\
Atom 1 \(z\) & \(2.39\times 10^{-7}\) & \(7.14\times 10^{-4}\) \\
Atom 2 \(x\) & \(3.26\times 10^{-7}\) & \(1.32\times 10^{-3}\) \\
Atom 2 \(y\) & \(1.61\times 10^{-6}\) & \(5.32\times 10^{-4}\) \\
Atom 2 \(z\) & \(1.43\times 10^{-6}\) & \(7.14\times 10^{-4}\) \\
\bottomrule
\end{tabular}
\end{table}

For the ground-to-first-excited coupling of MgO at \(\Gamma\), centered differences with \(s=2.5\times10^{-4}\,a_0\) gave maximum component discrepancies of \(2.37\times10^{-7}\,a_0^{-1}\) (LDA) and \(3.74\times10^{-7}\,a_0^{-1}\) (PBE). The largest discrepancy for a twelve-atom \(\mathrm{TiO_2}\) cell with PBE was \(1.39\times10^{-5}\,a_0^{-1}\).

\section{Mapping the primitive-cell and supercell coordinates}
\label{sec:si-fold}
The folding test used the LDA LiH chain with cell lengths \(4.4\), \(10\), and \(10\) \AA{} and the Li--H displacement specified in Section~\ref{sec:si-lih}. We projected the tripled-cell states onto the primitive \(\vQ=\mathbf 0\) sector before summing the three image derivatives. The forward and adjoint evaluations of the nonadiabatic force agreed within \(1.57\times10^{-12}\,\mathrm{Ry}/a_0\). Real and complex calculations at \(\Gamma\) agreed within \(1.88\times10^{-12}\,a_0^{-1}\), and serial and four-process evaluations agreed within \(3.54\times10^{-12}\,a_0^{-1}\).

For a supercell containing \(N\) replicas of the primitive cell, we write \(R_{\vT\kappa\alpha}=R_{\kappa\alpha}+T_\alpha\) in Cartesian coordinates at fixed lattice vectors.
For the same electronic states and relative phase, the chain rule gives
\begin{equation}
 d^{\mathrm{PC}}_{IJ,\kappa\alpha}
   =\sum_{\vT}d^{\mathrm{SC}}_{IJ,\vT\kappa\alpha}.
 \label{eq:collective}
\end{equation}
This coordinate moves every equivalent atom by the same physical distance.
A unit vector in the \(N\)-replica Cartesian space with equal parallel entries has amplitude \(1/\sqrt N\) per atom, so its projection equals the right-hand side divided by \(\sqrt N\).
The comparison requires a commensurate mesh, corresponding orbital and excitation spaces, and matching interactions.

\section{State ordering and circulation in strained cubic BN}
\label{sec:si-cbn}

We used a two-atom zinc-blende primitive cell with unstrained conventional lattice constant \(3.615\)~\AA{}.
We applied the deformation \(\mathbf 1+0.06\,\hat{\mathbf z}\hat{\mathbf z}^{\mathsf T}\) to the lattice and atomic positions, with \(\hat{\mathbf z}=[111]/\sqrt3\).
At fixed strain we translated only N along this axis, then selected the axial offset \(0.012\)~\AA{} from the scan in Figure~\ref{fig:cbn}.
The structure was held fixed without relaxation.
The PBE/TDA calculation used 4 occupied and 22 virtual orbitals, a \(48^3\) real-space grid, and a \(100\)~Ry cutoff.
We used the same B and N orbitals as for \hBN{} below.

The circular N displacement had radius \(2.5\times10^{-4}\)~\AA{} and orthonormal axes \((1,-1,0)/\sqrt{2}\) and \((1,1,-2)/\sqrt{6}\).
For each nondegenerate state on the loop, the phase of the closed product of successive same-state overlaps determines its Berry phase modulo \(2\pi\) for these real states.
We used 12, 4, 12, 8, and 4 equally spaced points for \(n=1,2,3,4,6\), respectively.
We integrated the analytic \(S_1/S_2\) NACV on the 12-point \(n=3\) loop by averaging its phase-continuous tangential projections and multiplying by the circumference.
The minimum separation from \(S_3\) on this loop was \(66.12\)~meV.
At primitive-cell \(\Gamma\), \(S_2\) is degenerate with \(S_3\) at the center, so we compare the Berry phase of \(S_1\) without treating \(S_1/S_2\) as an isolated pair.

\begin{table}[!htbp]
\centering
\caption[]{
Order of the nondegenerate level A and doublet E at the loop center, two principal half-splitting slopes of E, and the Berry phase of \(S_1\) in strained \textit{c}-BN.
}
\label{tab:cbn}
\small
\begin{tabular}{@{}cccccc@{}}
\toprule
\(n\)& E states
 & \(E(\mathrm A)-E(\mathrm E)\) (meV) & \(g_1\) (eV/\AA) & \(g_2\) (eV/\AA) & \(\gamma(S_1)\)\\
\midrule
1 & \(S_2/S_3\) & \(-23.57\) & 9.1018 & 9.1018 & 0 \\
2 & \(S_1/S_2\) & \(40.05\) & 7.9717 & 7.9717 & \(\pi\) \\
3 & \(S_1/S_2\) & \(68.06\) & 7.8112 & 7.8112 & \(\pi\) \\
4 & \(S_1/S_2\) & \(74.40\) & 7.7829 & 7.7829 & \(\pi\) \\
6 & \(S_1/S_2\) & \(77.55\) & 7.7779 & 7.7779 & \(\pi\) \\
\bottomrule

\end{tabular}
\end{table}

On the \(3^3\) mesh, the two states in E each carry \(99.94\%\) of their transition weight at \(\Gamma\).
The smaller singular value of the overlap between the doublets restricted to their common \(\Gamma\) channel is \(0.925\).
We obtained the slopes in Table~\ref{tab:cbn} by aligning the three lowest states at opposite displacements to the center using the unitary factor of their overlap matrix, then restricting the energy matrix to E before taking the two derivatives described below.

\section{Convergence and state tracking in the LiH chain}
\label{sec:si-lih}

For the B3LYP calculations the orthorhombic cell measured \(4.4\times20\times20\) \AA{} along the three axes. Li and H were at \((0.72,9.70,9.90)\) and \((2.30,9.92,10.06)\) \AA{}, giving a relative displacement of \((1.58,0.22,0.16)\) \AA. We used the molecular LiH orbital basis, a \(100\) Ry cutoff, a \(60\times256\times256\) grid, and the revised Spencer truncation of the Coulomb interaction.\cite{Spencer2008} The meshes were centered at \(\Gamma\).

For the nested nine- and 27-point meshes we restricted both expansions to the nine common wavevectors. The restricted overlap includes the occupied determinants at all shared points and is normalized by the retained amplitude norms. The best matches in both directions were \(S_1\) to \(S_1\) and \(S_2\) to \(S_2\), with normalized restricted overlap magnitudes of \(1.000000\) and \(0.999906\), respectively. The next largest scores were \(0.72808\) and \(0.90182\), respectively. The nine wavevectors retained \(33.33\%\) and \(37.32\%\) of the two reference states' squared amplitudes.

The 11- and 13-point meshes each share only \(\Gamma\) with the reference. To use the whole mesh we compared transition matrices in the same orthonormalized AO representation,
\begin{equation}
 \mathbf B(\vk)=\mS_\vk^{1/2}\mC_\vk,\qquad
 \mathbf T_I(\vk)=\mathbf B_{\mathrm v}(\vk)\mX^I_\vk\mathbf B_{\mathrm o}^\dagger(\vk).
\end{equation}
The orbital phases cancel against the corresponding transformations of the amplitudes. We represented each matrix element on the finer mesh by periodic Fourier interpolation and used the magnitude of the normalized Frobenius inner product summed over the mesh as a similarity score. This score measures the agreement of the transition matrices in a fixed basis. It is distinct from a many-electron overlap between crystals of different sizes. Periodic linear interpolation gave the same assignments. At three points both interpolations selected the same ranks, but the \(S_2\) scores were only \(0.669\) and \(0.739\), respectively. At five points they rose to \(0.889\) and \(0.946\). We therefore start the convergence comparison at five points.

\begin{table}[htbp]
\centering
\caption{Transition-matrix similarities with the 27-point reference. The closest competitor is the highest scoring alternative for \(S_2\) using Fourier interpolation. The last two columns compare the phase-aligned NACVs against two finite references.}
\label{tab:lih-match}
\small
\begin{tabular}{@{}crrrrrr@{}}
\toprule
 & \multicolumn{3}{c}{Fourier} & Linear & \multicolumn{2}{c}{Vector difference (\%)}\\
\cmidrule(lr){2-4}\cmidrule(lr){5-5}\cmidrule(l){6-7}
\(N_k\) & \(S_1\) & \(S_2\) & Competitor & \(S_2\) & 27 points & 21 points\\
\midrule
9 & 0.999981 & 0.986573 & 0.043584 & 0.990984 & 9.4973 & 9.4952\\
11 & 0.999999 & 0.995415 & 0.031798 & 0.994482 & 2.7625 & 2.7595\\
13 & 1.000000 & 0.998519 & 0.022283 & 0.996005 & 0.7742 & 0.7703\\
\bottomrule
\end{tabular}
\end{table}

Let \(z_I\) be the complex overlap or normalized inner product of state \(I\) on the test mesh with the corresponding reference state. To compare \(\vd_N\) with \(\vd_*\) we multiply the reference vector by \(p=z_1z_2^*/|z_1z_2^*|\). For the meshes in Figure~\ref{fig:lih}, these independently determined phases give the same vector differences to numerical precision as minimizing over a single relative phase. We use
\begin{equation}
 \epsilon_{\mathrm{vec}}=\frac{\|\vd_N-p\vd_*\|}{\|\vd_*\|},\qquad
 \epsilon_{\mathrm{norm}}=\left|\frac{\|\vd_N\|}{\|\vd_*\|}-1\right|,\qquad
 \theta=\arccos\frac{|\vd_N^\dagger\vd_*|}{\|\vd_N\|\|\vd_*\|}.
\end{equation}
With \(r=\|\vd_N\|/\|\vd_*\|\), the phase-minimized squared difference is \((r-1)^2+2r(1-\cos\theta)\). This separates the norm and angular contributions in Figure~\ref{fig:lih}.

For all meshes in the convergence series the spherical exchange cutoff was \(\min(4.4n,20,20)/2=10\)~\AA{}.
We imposed a relative displacement \(s\mathbf e\) of H with respect to Li while holding the center of mass of each cell fixed.
The magnitude of the nonadiabatic force projected onto this coordinate is
\begin{equation}
 H(\mathbf e)=\left|\mathbf e^{\mathsf T}
 \frac{M_{\rm Li}\mathbf h_{\rm H}-M_{\rm H}\mathbf h_{\rm Li}}
      {M_{\rm Li}+M_{\rm H}}\right|,
 \qquad M_{\rm Li}=6.941~\mathrm{u},\quad M_{\rm H}=1.008~\mathrm{u}.
\end{equation}
The longitudinal direction is the chain axis, and the transverse direction is the unit vector parallel to \((0,0.22,0.16)\).
These are geometric directions chosen at the reference structure.
Using 21 instead of 27 reference points leaves the first meshes meeting the \(1\%\) tolerance for the gap, full NACV, and transverse force projection unchanged at 9, 13, and 15 points, respectively.
In the B3LYP chain calculations we diagonalized the TDA matrix directly using 2 occupied and 10 virtual bands per \(\vk\).

\section{Sampling and local splitting in monolayer \texorpdfstring{\hBN{}}{h-BN}}
\label{sec:si-hbn}

The lattice vectors were \(a(1,0,0)\), \(a(1/2,\sqrt3/2,0)\), and \(c(0,0,1)\) with \(a=2.50\)~\AA{} and \(c=18.0\)~\AA{}.
B was at \((0.46,0.39,9.00)\)~\AA{} and N at a relative displacement \((a/2,a\sqrt3/6,0)\) before distortion.
We used PBE norm-conserving pseudopotentials, \(2s2p1d\) NAOs of radius \(6a_0\) for both species, a \(100\)~Ry cutoff, and a \(48\times48\times192\) real-space grid.
Four singlets were obtained from 4 occupied and 22 virtual bands per \(\vk\) using B3LYP in the ground state and TDA kernel.
The revised Spencer cutoff was \(\min(na,c)/2=9\)~\AA{} throughout.\cite{Spencer2008}
For \(n=30\) the sum used to normalize 900 equal weights was accumulated in extended precision to prevent roundoff from triggering the equal-weight check.
Relative to double-precision summation, the largest change among the 20 excitation energies at the five reference geometries was \(2.0\times10^{-12}\)~eV.

At each mesh we tracked the lowest pair by determinant overlaps from the symmetric configuration to the four displacements \((\pm\rho,0)\) and \((0,\pm\rho)\), with \(\rho=0.003125\)~\AA{}.
We rotated each displaced two-state energy matrix into the center basis using the unitary polar factor of the overlap, then removed its trace average.
For each coordinate we took the central difference of this traceless matrix and represented the resulting Hermitian derivative \(D\) by \((D_{11},\operatorname{Re}D_{12},\operatorname{Im}D_{12})\).
The two singular values of the resulting \(3\times2\) matrix give the principal half-splitting slopes \(g_1,g_2\) and we report \(\bar g=(g_1+g_2)/2\).
For \(n=30\) they are \(0.365486\) and \(0.365461\)~eV/\AA{}, and the residual splitting at the symmetric geometry is \(0.214\)~\(\mu\)eV.
Table~\ref{tab:hbn-slopes} compares the two slopes with the coupling at finite displacement.

Across meshes we interpolated the orthonormalized transition matrices of Section~\ref{sec:si-lih} onto the \(30\times30\times1\) reference mesh.
We orthonormalized each pair of vectorized transition matrices and took the smaller singular value of their overlap with the reference pair as a subspace similarity.
For \(n=21,24,27\), both Fourier and periodic linear interpolation gave scores of at least \(0.9957\) at the symmetric and \(+x\) geometries, while the other five candidate pairs scored below \(0.066\).
At the displaced geometry we also compared the individual transition matrices to distinguish the two roots.
The maximum pairwise force deviation among \(n=24,27,30\), using the denser mesh in the denominator, is \(0.069\%\).

For Figure~\ref{fig:hbn}b we computed the four lowest singlet excitation energies at 161 geometries on the \(27\times27\times1\) mesh.
In addition to the symmetric geometry, we sampled 32 equally spaced angles at each radius \(r=\rho/4,\rho/2,\rho,3\rho/2,2\rho\).
We subtracted the same energy, \([\omega_1(0)+\omega_2(0)]/2\), from both sheets and interpolated linearly in angle and radius.
The third excitation lay at least \(0.412\)~eV above the second throughout the scan.
The residual splitting at the center was \(0.214\)~\(\mu\)eV.
The angular mean of \(\Delta\omega_{12}/(2r)\) ranged from \(0.36529\) to \(0.36592\)~eV/\AA{} across the five rings.
At the outer radius its directional values ranged from \(0.35750\) to \(0.37426\)~eV/\AA{}, indicating a small departure from the isotropic linear model.

\begin{table}[!htbp]
\centering\small
\caption[]{
Splitting and tangential components at \((\rho,0)\) in \hBN{} and the principal half-splitting slopes near the symmetric configuration.
The units of \(\Delta\omega\), \(d\), and \(h\) are meV, \(\text{\AA}^{-1}\), and eV/\AA{}, respectively.
Both slopes are in eV/\AA{}.
}
\label{tab:hbn-slopes}
\begin{tabular}{@{}rrrrrr@{}}
\toprule
\(n\) & \(\Delta\omega_{12}\) & \(|d_{12}^{\mathrm N,y}|\) & \(|h_{12}^{\mathrm N,y}|\) & \(g_1\) & \(g_2\)\\
\midrule
9 & 1.287141 & 159.97808 & 0.205914 & 0.205971 & 0.205950 \\
12 & 1.903669 & 159.94853 & 0.304489 & 0.304611 & 0.304588 \\
15 & 2.169839 & 159.93879 & 0.347041 & 0.347197 & 0.347173 \\
18 & 2.254122 & 159.93525 & 0.360514 & 0.360682 & 0.360657 \\
21 & 2.276929 & 159.93392 & 0.364158 & 0.364331 & 0.364306 \\
24 & 2.282582 & 159.93323 & 0.365061 & 0.365235 & 0.365210 \\
27 & 2.283880 & 159.93323 & 0.365268 & 0.365443 & 0.365418 \\
30 & 2.284149 & 159.93311 & 0.365311 & 0.365486 & 0.365461 \\
\bottomrule

\end{tabular}
\end{table}

\section{Mesh convergence and numerical sensitivity}
\label{sec:si-thresholds}
\subsection{Comparison of sampling errors at matched geometries}
For each system we compared the individual excitation energies at the geometry used for the analytic vector.
Table~\ref{tab:combined} gives scalar deviations as \(100|a_n/a_*-1|\) and vector deviations as \(100\epsilon_{\mathbf v}\) from eq~\ref{eq:vec-error}.

\begin{table}[!htbp]
\centering\small
\caption[]{
Relative deviations in percent at the geometry used for each NACV.
The energy column gives the larger of the two relative excitation-energy deviations.
The projection is the transverse relative displacement in LiH and the N sublattice \(y\) displacement in \hBN{}.
The reference meshes are \(27\times1\times1\) and \(30\times30\times1\), respectively.
}
\label{tab:combined}
\begin{tabular}{@{}lrrrrrr@{}}
\toprule
System & \(n\) & Energy & Gap & \(\vd\) & \(\mathbf h\) & Projection\\
\midrule
LiH & 5 & 1.2578 & 10.7243 & 89.1273 & 70.8781 & 57.2741 \\
 & 7 & 0.3760 & 2.9768 & 30.3827 & 27.2203 & 28.9485 \\
 & 9 & 0.1202 & 0.9374 & 9.4973 & 8.7703 & 12.0646 \\
 & 11 & 0.0377 & 0.2933 & 2.7625 & 2.5877 & 4.5068 \\
 & 13 & 0.0116 & 0.0899 & 0.7742 & 0.7364 & 1.5724 \\
 & 15 & 0.0035 & 0.0272 & 0.2175 & 0.2116 & 0.5285 \\
 & 17 & 0.0011 & 0.0082 & 0.0631 & 0.0632 & 0.1739 \\
 & 19 & \(3.14\times10^{-4}\) & 0.0024 & 0.0191 & 0.0197 & 0.0563 \\
 & 21 & \(9.24\times10^{-5}\) & \(7.18\times10^{-4}\) & 0.0060 & 0.0063 & 0.0178 \\
\addlinespace[4pt]
h-BN & 9 & 1.1415 & 43.6490 & 0.1945 & 43.6362 & 43.6331 \\
 & 12 & 0.2460 & 16.6574 & 0.0478 & 16.6510 & 16.6494 \\
 & 15 & 0.0507 & 5.0045 & 0.0186 & 5.0018 & 5.0011 \\
 & 18 & 0.0097 & 1.3146 & 0.0084 & 1.3135 & 1.3132 \\
 & 21 & 0.0017 & 0.3161 & 0.0039 & 0.3157 & 0.3156 \\
 & 24 & \(2.35\times10^{-4}\) & 0.0686 & 0.0014 & 0.0686 & 0.0685 \\
 & 27 & \(1.77\times10^{-5}\) & 0.0118 & \(5.24\times10^{-4}\) & 0.0117 & 0.0117 \\
\bottomrule

\end{tabular}
\end{table}
\FloatBarrier
\subsection{Orbital response and screening of exchange derivatives}
In the B3LYP/TDA series, we converged the ground-state density to \(10^{-11}\) for LiH and \(10^{-12}\) for \hBN{}.
The Davidson solver in \hBN{} used an eigenvalue change threshold of \(10^{-13}\).
In both systems we solved the adjoint orbital response (\(Z\)-vector) equations by conjugate gradients and required the explicitly recomputed Euclidean residual norm to fall below \(10^{-10}\).
For the mesh series in Figures~\ref{fig:lih} and~\ref{fig:hbn}, the thresholds for the \(\partial_\xi\mathbf c\) and \(\partial_\xi\mathbf V\) blocks in eq~\ref{eq:ri-derivative} were \(10^{-4}\) and \(10^{-1}\), respectively.
For each Cartesian direction, we retained an atom-pair block if its largest absolute element exceeded the corresponding threshold.
The thresholds on the undifferentiated \(\mathbf c\) and \(\mathbf V\) blocks were \(10^{-4}\) and \(10^{-1}\) throughout.

For each mesh listed in Table~\ref{tab:control-mesh} we repeated the calculation of \(\vd_{12}\) twice at the original geometry.
The first test (\(Z\)) tightened the adjoint residual tolerance to \(10^{-12}\).
The second (\(\partial\mathrm{RI}\)) restored the \(10^{-10}\) tolerance and set both derivative screening thresholds to zero.
This test retains the localized fitting approximation and all other integral screening settings.
Each comparison used the same executable, electronic solver, and number of MPI processes as the corresponding original calculation.

\begin{table}[!htbp]
\centering\small
\caption[]{
Maximum changes at fixed mesh across the six LiH and five \hBN{} calculations in each test.
Each percentage uses the original value at the same mesh as the reference, with vectors aligned as in eq~\ref{eq:vec-error}.
The last column gives the maximum absolute change of the projected force in eV/\AA{}.
}
\label{tab:control-fixed}
\begin{tabular*}{.98\linewidth}{@{\extracolsep{\fill}}llrrrr@{}}
\toprule
System & Test & \(\vd\) (\%) & \(\mathbf h\) (\%) & \(H_{\mathbf u}\) (\%) & \(|\delta H_{\mathbf u}|\) \\
\midrule
LiH & \(Z\) & \(4.69\times10^{-8}\) & \(4.70\times10^{-8}\) & \(1.42\times10^{-7}\) & \(4.69\times10^{-12}\) \\
 & \(\partial\mathrm{RI}\) & 0.0454 & 0.0454 & 0.7537 & \(2.48\times10^{-5}\) \\
\addlinespace[3pt]
\hBN{} & \(Z\) & \(1.61\times10^{-5}\) & \(1.61\times10^{-5}\) & \(6.24\times10^{-6}\) & \(2.28\times10^{-8}\) \\
 & \(\partial\mathrm{RI}\) & \(2.02\times10^{-5}\) & \(2.02\times10^{-5}\) & \(2.02\times10^{-5}\) & \(6.17\times10^{-8}\) \\
\bottomrule

\end{tabular*}
\end{table}

Table~\ref{tab:control-fixed} includes small variations from repeating the ground-state and excitation calculations.
The largest change in an individual excitation energy was below \(6\times10^{-13}\)~eV.
Since \(\mathbf h=\Delta\vd\), the fixed-mesh changes in the two vectors are closely related.
We then recomputed the mesh deviations using the reference from each test.
Tightening the adjoint tolerance changed the projected force deviations by less than \(10^{-5}\) percentage points in either system.
Table~\ref{tab:control-mesh} compares the two treatments of the exchange derivatives.

\begin{table}[!htbp]
\centering
\caption[]{
Mesh deviations (\%) and absolute projected forces (eV/\AA{}) with the original derivative screening (A) and with both derivative thresholds set to zero (B).
Each column uses its own 27-point LiH or \(30\times30\) \hBN{} reference.
}
\label{tab:control-mesh}
\footnotesize\setlength{\tabcolsep}{2.2pt}
\begin{tabular*}{\linewidth}{@{\extracolsep{\fill}}lrrrrrrrrr@{}}
\toprule
 & & \multicolumn{2}{c}{\(\epsilon_{\vd}\) (\%)} & \multicolumn{2}{c}{\(\epsilon_{\mathbf h}\) (\%)} & \multicolumn{2}{c}{\(\epsilon_{H_{\mathbf u}}\) (\%)} & \multicolumn{2}{c}{\(H_{\mathbf u}\) (eV/\AA{})}\\
\cmidrule(lr){3-4}\cmidrule(lr){5-6}\cmidrule(lr){7-8}\cmidrule(l){9-10}
System & \(n\) & A & B & A & B & A & B & A & B\\
\midrule
LiH & 9 & 9.49729 & 9.49667 & 8.77031 & 8.76975 & 12.06456 & 11.98063 & 0.00329603 & 0.00332087 \\
 & 11 & 2.76250 & 2.76233 & 2.58768 & 2.58754 & 4.50684 & 4.47904 & 0.00357931 & 0.00360390 \\
 & 13 & 0.77420 & 0.77416 & 0.73635 & 0.73632 & 1.57237 & 1.56367 & 0.00368930 & 0.00371389 \\
 & 15 & 0.21750 & 0.21749 & 0.21162 & 0.21162 & 0.52846 & 0.52581 & 0.00372843 & 0.00375305 \\
 & 21 & 0.00598 & 0.00598 & 0.00628 & 0.00628 & 0.01782 & 0.01775 & 0.00374757 & 0.00377222 \\
 & 27 & \multicolumn{1}{c}{--} & \multicolumn{1}{c}{--} & \multicolumn{1}{c}{--} & \multicolumn{1}{c}{--} & \multicolumn{1}{c}{--} & \multicolumn{1}{c}{--} & 0.00374824 & 0.00377289 \\
\addlinespace[3pt]
\hBN{} & 12 & 0.04779 & 0.04778 & 16.65102 & 16.65103 & 16.64937 & 16.64938 & 0.30448903 & 0.30448897 \\
 & 18 & 0.00843 & 0.00842 & 1.31352 & 1.31352 & 1.31324 & 1.31324 & 0.36051361 & 0.36051357 \\
 & 21 & 0.00387 & 0.00387 & 0.31569 & 0.31570 & 0.31558 & 0.31558 & 0.36415816 & 0.36415812 \\
 & 27 & 0.00052 & 0.00052 & 0.01173 & 0.01172 & 0.01171 & 0.01171 & 0.36526825 & 0.36526822 \\
 & 30 & \multicolumn{1}{c}{--} & \multicolumn{1}{c}{--} & \multicolumn{1}{c}{--} & \multicolumn{1}{c}{--} & \multicolumn{1}{c}{--} & \multicolumn{1}{c}{--} & 0.36531102 & 0.36531098 \\
\bottomrule

\end{tabular*}
\end{table}

In LiH the transverse projection at 15 points differs from the 27-point value by \(0.528\%\) with screening and \(0.526\%\) without derivative screening.
Comparing the screened 15-point value with the 27-point value obtained without derivative screening would give \(1.178\%\), combining two distinct numerical changes.

\subsection{An energy-only check of the tangential force in \texorpdfstring{\hBN{}}{h-BN}}
The local model in eq~\ref{eq:local} also allows an estimate of the tangential force at \((\rho,0)\) using only the splittings at two other geometries,
\begin{equation}
 g_y(\rho)=\frac{\Delta\omega_{12}(0,\rho)+\Delta\omega_{12}(0,-\rho)}{4\rho}.
\end{equation}
Neither calculation required orbital response to a nuclear displacement.
At \(n=12\) and \(30\), \(g_y\) is \(0.304599\) and \(0.365473\)~eV/\AA{}, respectively.
The relative deviation is \(16.656\%\), compared with \(16.649\%\) for \(|h_{12}^{\mathrm N,y}(\rho,0)|\).
Agreement of the trends supports the local model, whose isotropic linear form need not hold at larger displacements.
\end{document}